%% file: magnetometer.tex
\documentclass[a4paper,11pt]{article}
\usepackage{jinstpub}
\usepackage{orcidlink}
\usepackage{xspace}
\usepackage{siunitx}
\usepackage{booktabs}
\usepackage{graphicx}
\usepackage{caption}
\usepackage{subcaption}
\usepackage{comment}

\usepackage{lineno}

\input{sections/commands}

\input{sections/frontpage}

\begin{document}
\maketitle
\flushbottom

\input{sections/1.Introduction}

\input{sections/2.KickerSystem}

\input{sections/3.MagnetometerPrinciple}

\input{sections/4.TheHardware}
\input{sections/4.1.BreadboardPeriscope}
\input{sections/4.2.FiberMagnetometer}

\input{sections/5.OperationsCalibrations}

\input{sections/5.1.OperatingBread}
\input{sections/5.2.OperatingFiber}

\input{sections/6.Systematics}

\input{sections/7.Results}

\acknowledgments
\input{sections/acknowledgments}

\bibliographystyle{JHEP}
\bibliography{biblio.bib}

\end{document}

%% file: sections/commands.tex
\newcommand{\gm}{\ensuremath{g-2}\xspace}
\newcommand{\wa}{\ensuremath{\omega_{a}}\xspace}

\newcommand{\amu}{\ensuremath{a_{\mu}}\xspace}
\newcommand{\oa}{\ensuremath{\omega_{a}}\xspace}

\newcommand{\gmtwo}{\gm}

%% file: sections/frontpage.tex
\title{Faraday-Effect Magnetometers for Precision Field Measurements in the Fermilab Muon \gm Storage Ring}

{\note{Corresponding author.}\note{Now at Fermi National Accelerator Laboratory (FNAL), Batavia (IL), USA}\note{Now at Laboratori Nazionali di Frascati (LNF), Frascati, Italy.}\note{Now at Yonsei Center for Research Facilities, Yonsei, South Korea}\note{Now at Innovative Solutions R\&D LLC, Stony Brook (NY), USA}}
\author[l,2]{M.~Bressler\orcidlink{0000-0001-8972-2576}}
\author[g]{, G.~Cantatore\orcidlink{0000-0001-7813-9772}}
\author[a,4]{, S.~Chang\orcidlink{0009-0004-5234-7273}}
\author[k]{, S.~Charity\orcidlink{0000-0003-0322-933X}}
\author[e]{, A.~Driutti\orcidlink{0000-0003-0771-5642}}%
\author[c]{, A.~Fioretti\orcidlink{0000-0002-3503-5743}}%
\author[c]{, C.~Gabbanini\orcidlink{0000-0002-8348-4041}}%
\author[i]{, A.~Gioiosa\orcidlink{0000-0003-2795-2602}}%
\author[e,1,3]{, P.~Girotti\orcidlink{0000-0002-2611-2313}}%
\author[e]{, M.~Incagli\orcidlink{0000-0001-8197-2466}}%
\author[m]{, J.~Kaspar}%
\author[l]{, D.~Kawall\orcidlink{0000-0002-1151-4045}}%
\author[j]{, A.~Keshavarzi\orcidlink{0009-0005-0442-3072}}
\author[l,1]{, D.~Kessler\orcidlink{0000-0002-0003-4062}}%
\author[d]{, A.~Lusiani\orcidlink{0000-0002-6876-3288}}%
\author[b]{, R.~Madrak\orcidlink{0000-0003-4555-4886}}%
\author[b]{, H.~Nguyen\orcidlink{0009-0003-0674-7869}}%
\author[a]{, S.~Park\orcidlink{0000-0001-9820-9846}}%
\author[a,h,5]{, Y.~K.~Semertzidis\orcidlink{0000-0001-7941-6639}}%
\author[f]{, M.~Sorbara\orcidlink{0000-0002-3996-0370}}%
\author[b]{, C.~Stoughton\orcidlink{0000-0002-3479-5388}}

\affiliation[a]{Center for Axion and Precision Physics (CAPP), Institute for Basic Science (IBS), Daejeon, South Korea}
\affiliation[b]{Fermi National Accelerator Laboratory (FNAL), Batavia (IL), USA}
\affiliation[c]{INFN and Istituto Nazionale di Ottica, CNR-INO, Pisa, Italy}
\affiliation[d]{INFN and Scuola Normale Superiore, Pisa, Italy}
\affiliation[e]{INFN and University of Pisa, Pisa, Italy}
\affiliation[f]{INFN and University of Roma Tor Vergata, Roma, Italy}
\affiliation[g]{INFN and University of Trieste, Trieste, Italy}
\affiliation[h]{Korea Advanced Institute of Science and Technology (KAIST), Daejeon, South Korea}
\affiliation[i]{Universit\`a degli Studi del Molise, Pesche, Italy}
\affiliation[j]{University College London (UCL), London, UK}
\affiliation[k]{University of Liverpool, Liverpool, UK}
\affiliation[l]{University of Massachusetts, Amherst (MA), USA}
\affiliation[m]{University of Washington, Seattle, Washington, USA}

\emailAdd{paolo.girotti@lnf.infn.it}
\emailAdd{dskessler@umass.edu}

\abstract{The Muon $g-2$ Experiment (E989) at Fermilab requires a precise determination of the storage ring's magnetic field to measure the muon anomalous magnetic moment, $a_\mu$, with a precision of 127 ppb. A kicker system provides short $\sim$120 ns magnetic pulses to steer the muon beam into the nominal orbit right after injection. These pulses induce long lasting eddy currents in the vacuum chamber and kicker plates, producing magnetic field perturbations. These transients, approximately 20 mG in magnitude, decay over tens of microseconds and persist into the critical 30–700 $\mu$s muon precession measurement window. This article describes the design and operation of two specialized Faraday magnetometers - a free-space laser system and a fiber-coupled system - developed to characterize these transient fields. Both systems utilize the rotation of polarized laser light in Terbium-Gallium-Garnet (TGG) crystals to achieve a sensitivity of $10^{-7}$ T (1 mG) with MHz-range bandwidth. These instruments together successfully quantified the effect of the kicker transient on the determination of $a_\mu$, yielding a correction of  37 $\pm$ 22 ppb to the measured value.}

\keywords{Instrumentation for particle accelerators and storage rings - high energy (linear accelerators, synchrotrons), Polarimeters, Optical sensory systems, Detector alignment and calibration methods (lasers, sources, particle-beams)}

%% file: sections/1.Introduction.tex
\section{Introduction}
\label{sec:intro}

The Muon \gm Experiment (E989), based at Fermilab, has measured with an accuracy of \SI{127}{ppb}~\cite{PRL2025,PRD456} the muon magnetic anomaly \amu , thus testing with high precision the Standard Model of Particle Physics.

The storage ring measurement of the muon anomaly is determined from the difference between the spin precession frequency $\omega_{s}$ and cyclotron frequency $\omega_{c}$ of a charged particle orbiting in a uniform magnetic field $\vec{B}$.
For a particle with momentum and spin vectors in a plane perpendicular to $\vec{B}$, a classical calculation of the difference of these frequencies yields the anomalous precession frequency $\omega_{a}$,
\begin{equation}
\oa = \omega_s - \omega_c = g\frac{e}{2m}B - \frac{e}{m}B =  \amu \frac{e}{m}B
\label{eq:oa}
\end{equation}
so that
\begin{equation}
\amu = \frac{\oa}{B} \frac{m}{e}
\label{eq:amu}
\end{equation}
Here $m$ and $e$ are the muon mass and charge. A relativistic calculation modifies the expressions for $\omega_s$ and $\omega_c$, but the precession frequency difference~\ref{eq:oa} remains unaffected\footnote{This is due to a specific relativistic effect called \textit{Thomas precession} \cite{Thomas01011927}}.
Thus the experiment relies on a precise measurement of the precession frequency \oa and of the magnetic field $B$.
In order to reach the final precision of \SI{127}{ppb}, both the precession frequency and the magnetic field have to be known with a systematic uncertainty which is $<$ \SI{70}{ppb}, given a statistical contribution of \SI{100}{ppb}.

The experiment uses \SI{3.1}{GeV/c} polarized muons produced at the Fermilab Muon Campus injected into a \SI{7.112}{m} radius storage ring. A superferric magnet generates a homogeneous vertical \SI{1.45}{T} dipole field~\cite{OnKimRF} that provides weak horizontal focusing of the beam and drives the muon spin precession.
Two key components of the storage ring are kicker magnets~\cite{schreckenberger_fast_2021}, which direct the injected muons onto the central orbit of the storage ring, and electrostatic quadrupoles,  which provide vertical focusing of the stored beam~\cite{SEMERTZIDIS2003458,OnKimRF}. To prevent the quadrupoles from sparking, the vacuum level inside the storage region is kept below the value of \SI{3e-6}{Torr}.
These two fast switching storage ring elements introduce transient perturbations to the magnetic field that have to be taken into proper account in order to reach the desired precision in the final result~\cite{PRD23}. The instruments described in this paper are built to measure the transients generated by the kickers.

The precession frequency \wa is extracted from a fit to the number of positrons $N(t)$ from muon decay detected above an energy threshold~\cite{E989wapaper,PRD456}:
\begin{equation}
N(t)\approx N_{0}e^{-t/\tau}\left(1+A\cos\left(\omega_{a}t-\phi_{0}\right)\right).
\end{equation}
When the magnetic field varies over the muon lab-frame lifetime $\tau \approx$ \SI{64.4}{\us}, the argument of the cosine $\omega_{a}t-\phi_{0} \equiv \phi(t)$ which indicates the phase of the muon spin is modified:
\begin{equation}
\phi(t) \, \Rightarrow \, -\phi_{0}+a_{\mu}\frac{e}{m} \left[ B_{0}t+\int_{0}^{t}\Delta B(t')dt' \right] .
\label{eq:IntegralCorrection}
\end{equation}
This article describes the measurement of  a correction $\Delta B(t)$ to the main dipole field $B_{0}$ introduced by the kicker system, and how it has been measured using a magnetometer based on the Faraday rotation of polarized laser light passing through a dielectric crystal in the presence of a magnetic field.
For cross-checking results, two such devices were independently developed by separate teams, installed between the kicker plates in two different sections, and used to measure the transient.
In one device, refered to as the \textit{free-space laser magnetometer}, the laser and the optics is mounted outside the storage ring and the beam transmitted through a vacuum flange with a glass viewport.
In the second device, referred to as the \textit{fiber magnetometer},
the laser beam is transmitted to the optics, mounted inside the storage ring, through optical fibers.

These compact Faraday magnetometers measured the time-dependent magnetic field  with a sensitivity of order $10^{-7}$~T in a few MHz bandwidth. Additionally, higher bandwidth $\sim$\SI{100}{MHz} could be achieved at lower sensitivity $10^{-5}$~T using alternate configurations for data acquisition. With some modification, these devices could be used in broader applications for measuring magnetic fields in fast AC dipoles or other pulsed magnets.

%% file: sections/2.KickerSystem.tex
\section{Kicker system and  transient magnetic field}
\label{sec:kicker}

The kicker system is described in detail in~\cite{schreckenberger_fast_2021}.
Its role is to move muons
into the nominal orbit by a series of three magnetic kicks provided by three 1.27-m-long non-ferric aluminum kicker electromagnets that are placed at an azimuthal distance of $\pi/2$ with respect to the muon injection point. The kickers are referred to as K1, K2, and K3, numbered from upstream, i.e. from the first kicker that the muons reach on their orbit, to downstream. In that area, the muon beam crosses the central storage radius at an angle of $\sim$ \SI{10.8}{mrad}.
Pulsing the kickers at $\sim$\SI{4.3}{kA} during the first turn after injection reduces the total magnetic field in the kicker region, resulting in a total field perturbation of \SI{1.1}{kG \cdot m}. This brief reduction deflects the muons onto the radially centered trajectory.

\begin{figure}[ht]
  \centering
  \includegraphics[width=0.7\textwidth]{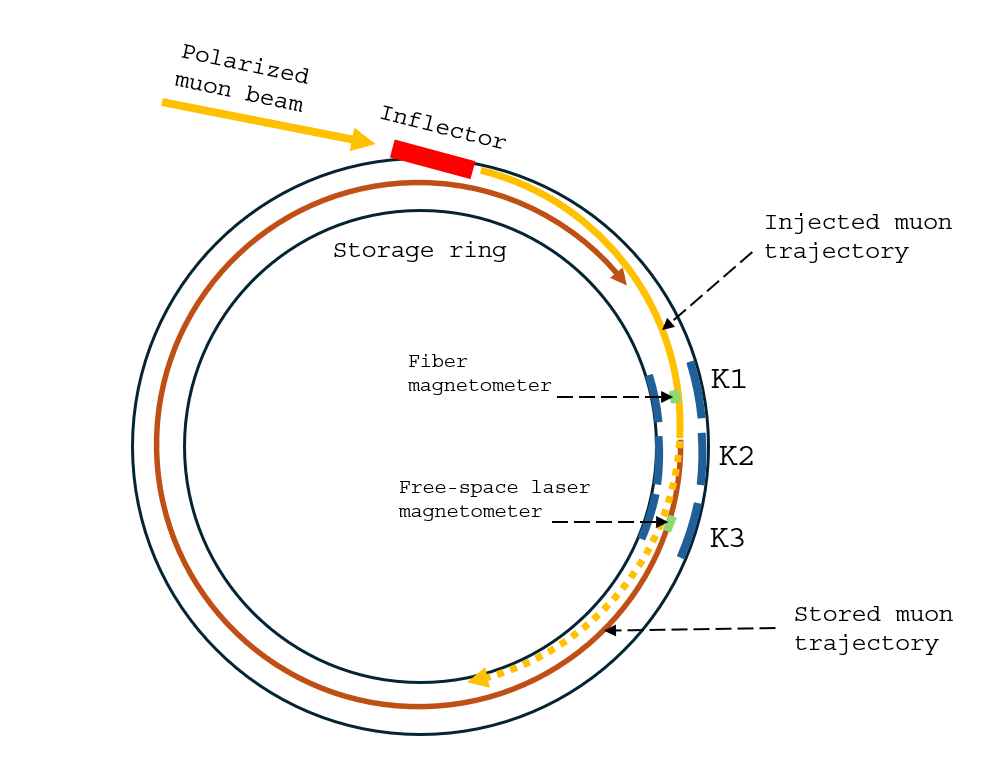}
  \caption{The Kicker system shifts the muon bunches to the central orbit.}\label{fig:kick}
\end{figure}

Figure \ref{fig:kick} illustrates the effect of the kicker magnets on the beam geometry.

However, eddy currents induced locally in the vacuum chamber structures produce a transient magnetic field in the storage volume that lasts for several hundreds of microseconds before dying out, thus modifying the effective magnetic field observed by the muons during the \oa precession measurement.

\begin{figure}[ht]
  \centering
  \includegraphics[width=0.49\textwidth]{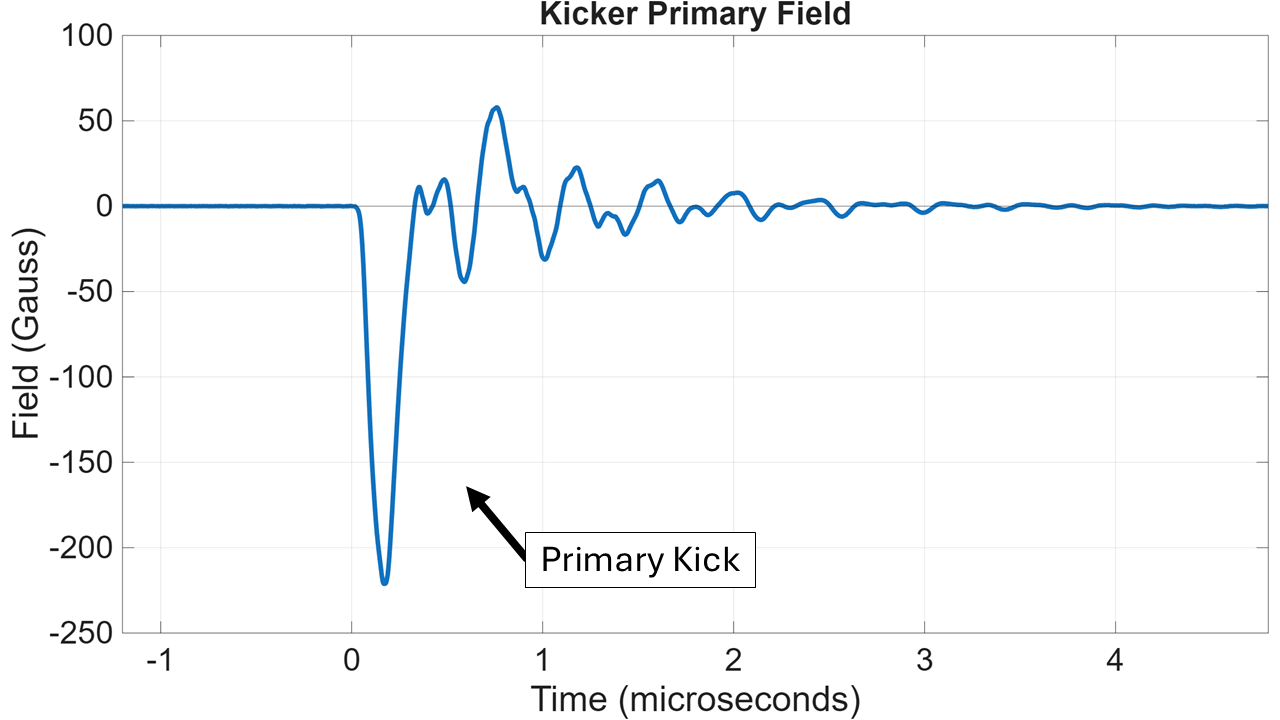}
  \hfill
  \includegraphics[width=0.49\textwidth]{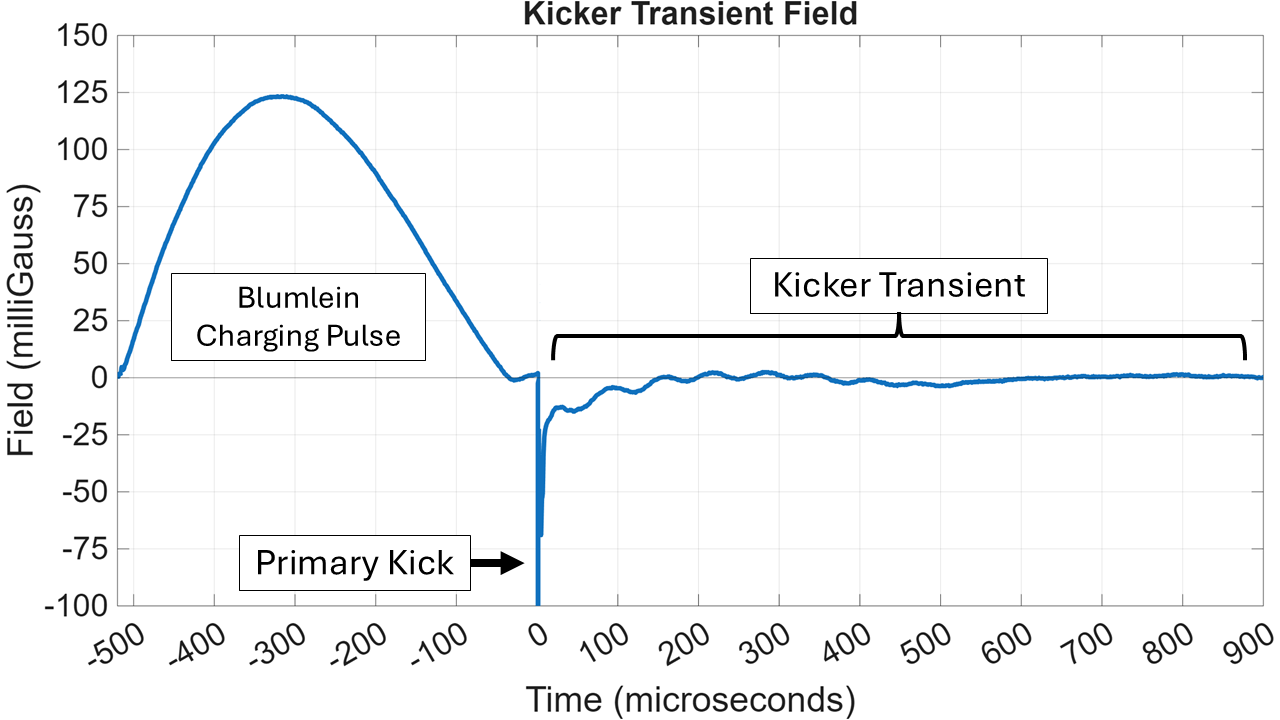}
  \caption{Left panel: The kicker pulse producing a magnetic field peak of $\sim$\SI{230}{G} and a ringing that dies out in few microseconds, as measured by the fiber magnetometer with
  high bandwidth sensors. Right panel: Plot of the magnetic field over longer time scales, measured by the fiber magnetometer with normal configuration. The kicker pulse, at $t=0$, is off scale in the right plot. The plot shows a large initial bump of $\sim$\SI{125}{mG} from the charging of the Blumlein system before the kick (see text) and a decaying transient field $\Delta B(t)$ of order \SI{20}{mG} from eddy currents induced after the kick. The transient field extends through the muon precession measurement interval [30,700]~$\mu$s. Measuring it is the primary goal of the magnetometers.}
  \label{fig:FigKick1Shape}
\end{figure}

The structure of the magnetic field induced by the kicker system, and precisely measured by the magnetometers, is shown in  Figure~\ref{fig:FigKick1Shape}.
The left panel shows the kick itself, with some ringing occurring after the main pulse, while the right panel shows the complete waveform extending into the muon precession measuring window of 30-700~$\mu$s.
Half a millisecond before the muons are injected, the charging of the Blumlein transformers draws current from the plates inducing a magnetic field of $\sim$\SI{130}{mG} a few hundred microseconds before injection.
At $t=0$, muons are injected and a magnetic pulse of 220-240~G depending on operating conditions, opposite to the main field, is applied for a duration of roughly \SI{120}{ns}.
The very fast rise and fall induce eddy currents in all nearby metal, in particular in the kicker plates and vacuum chamber, which give rise to additional magnetic fields whose strength is difficult to predict precisely.
These transient fields of $\sim$\SI{20}{mG} decay exponentially in a time scale of tens of microseconds, thus persisting into the fit window of $\omega_a$ and affecting the measurement.
The kick is repeated 8 times at \SI{10}{\ms} intervals according to the arrival of new muon bunches. Each muon bunch decays well before the arrival of a new one. Two such 8-kick trains are separated by \SI{200}{\ms} and are repeated every accelerator cycle of \SI{1.4}{s}.

%% file: sections/3.MagnetometerPrinciple.tex
\section{The Faraday Magnetometer}
\label{sec:Magnetometer}

The goal of the Faraday magnetometer systems is to measure the transient magnetic fields from kicker eddy currents with mG-level precision, in order to keep the systematic error on the field measurement at the level of a few tens of ppb.
It should be noted that the kicker plates cover only $\sim 8\%$ of the Storage Ring circumference. Due to this, knowledge of the transient field at the $10^{-7}$ level with respect to the \SI{1.45}{T} main field is sufficient to reach the $\sim$\SI{10}{ppb} goal required by the \amu measurement.

Measurement of such a transient field is difficult for various reasons: firstly because it is a small perturbation of a few milliGauss on top of a large $1.45\,{\rm T}$ static field, secondly because of its fast evolution and decay (tens of $\mu s$ range) that requires the measurement apparatus to have $\sim$MHz bandwidth, and finally beause of the constraints about the materials to be used (vacuum compatible, non metallic). This precludes the use of magnetometers based on Nuclear Magnetic Resonance (NMR), Giant Magnetoresistance (GMR), Hall sensors, fluxgates, and most other magnetometers.

\subsection{Measuring the Faraday effect}
\label{sec:measurement_principle}

 The kicker transient field measurement is based on the Faraday effect, where linearly-polarized light passing through a dielectric experiences a polarization rotation proportional to the strength of an external magnetic field directed along its axis of propagation. This technique was used to estimate the transient field in the BNL E821 $g-2$ experiment~\cite{Efstathiadis:2003fs, BNLFinal} and to measure the main kick pulse. In a Faraday magnetometer, a dielectric crystal is held at the target location, and a linearly-polarized laser beam is directed through the crystal parallel to the target magnetic field.
 The field strength is determined by measuring the change in laser polarization angle when the magnetic field is activated or deactivated. Requiring only a dielectric crystal and optical light-guiding components at the field location, this method allows for vacuum-safe magnetometry free of any metal components which could otherwise perturb the target field.

The rotation angle $\phi$ of the light polarization is given by Equation~\ref{eqn:FaradayAngle}
\cite{faraday1845experimental}, where $V$ is the Verdet constant of the dielectric, $\vec{B}$ is the magnetic field, and $\vec{L}$ is the path vector of light through the dielectric.

\begin{equation} \label{eqn:FaradayAngle}
    \phi = V\vec{B}\cdot\vec{L}
\end{equation}

A positive Verdet constant $V$ corresponds to an anticlockwise rotation when the direction of propagation is parallel to the magnetic field, and to a clockwise rotation when the direction of propagation is anti-parallel. Thus if a ray of light is passed through a material and reflected back through it, the rotation doubles.

The material used in the magnetometer system is a TGG (Terbium-Gallium-Garnet) crystal which has a Verdet constant of $V_r = 132$ \SI{}{rad/(T\cdot m)}, at $\lambda=639$ \SI{}{nm} (red light) and $V_r = 456$ \SI{}{rad/(T\cdot m)}, at $\lambda=406$ \SI{}{nm} (blue light).
For example, in a crystal of \SI{3}{cm} height, the expected rotation of the polarization vector for a red laser due to a perturbation of \SI{1}{mG} added on top of $B_0$ = \SI{1.45}{T} is
\begin{equation}
    \phi \sim 132 \dfrac{\mathrm{rad}}{\mathrm{T\, m}} \cdot 10^{-7}\, \mathrm{T} \cdot 0.06\,\mathrm{m} \sim 1\, \mu \mathrm{rad}
\end{equation}
Thus the optical system has to match this level of sensitivity.

The devices described in this article rely on fundamentally similar optical and data acquisition components, with the difference lying in the laser wavelength, how laser light is propagated, and how photodiode signals are recorded. In both systems, polarized laser light is passed through the TGG crystals before being split into two perpendicular polarization components by a polarizing beam splitter, then each of the two orthogonally-polarized beams is propagated to a photodiode to convert light intensity to photocurrent, which is converted to a voltage by a transimpedance amplifier. The measurement is then achieved by observing the intensity decrease on one photodiode and correspondingly increase on the other, indicating rotation of the polarization vector with respect to the beam splitter. The polarizing beam splitter follows Malus's law for both polarization axes; the intensity exiting the beam splitter along each path and thus impinging on the photodiode is proportional to $\cos^2\phi_r$ where $\phi_r$ is the angle between the polarization vector and the transmission axis for the given path out of the beam splitter. Since the two axes are perpendicular, if we arbitrarily reference $\phi$ to one of them this means that the intensity in one beam is $I_0\cos^2\phi$ and the other is $I_0\sin^2\phi$, the incident intensity $I_0$ being conserved in the idealized case.

While a measurement of the rotation of the polarization is possible using just one of these axes or a single-axis polarizing filter, additional sensitivity and common-mode noise suppression in the electronics is gained by subtracting the photocurrents from the two photodiodes. Both magnetometer systems do this in hardware. For a beam intensity $I_1$ incident on a photodiode with responsivity $\mathcal{R}_1$ being read out over a transimpedance amplifier with feedback resistor $R$, the output voltage is $V_1=R\mathcal{R}_1I_1$. As stated above, if the intensities are varying as (say) $I_1=I_0\cos^2\phi$ and $I_2=I_0\sin^2\phi$, the difference voltage output from the two photodiodes is
\begin{equation}
    V_\text{out} = R\left[\mathcal{R}_2I_0\sin^2\phi - \mathcal{R}_1I_0\cos^2\phi\right],
\end{equation}
taking the resistance as equal, in case
the photodiode transimpedance amplifier voltages are recorded as separate channels,
or common, in case
photocurrents are subtracted before the transimpedance amplifier.
In the two magnetometers described in the next sections, both approaches have been used.
By the half-angle trigonometric identities, this can be rewritten as
\begin{equation}\label{eq:vout}
    V_\text{out} = \frac{RI_0}2\left[\mathcal{R}_2 - \mathcal{R}_1 - \left(\mathcal{R}_2 + \mathcal{R}_1\right)\cos(2\phi)\right].
\end{equation}
The factors $\frac{RI_0(\mathcal{R}_2-\mathcal{R}_1)}2$ and $\frac{RI_0(\mathcal{R}_2+\mathcal{R}_1)}2$ can be collected into empirical terms $V_0$ and $V_{\text{max}}$, respectively, which we extract from calibration data (see Sections \ref{sec:infncalibration} and \ref{sec:umasscalibration}).

From Eq.~\ref{eq:vout}, the maximum device sensitivity $\frac{dV_{\text{out}}}{d\phi}$ occurs when $\phi = (2n-1)\pi/4$ for $n\in\mathbb{Z}$, we therefore prepare the beam incident on the TGG crystals such that at $B_0$ = \SI{1.45}{T}, the beam emerging from the crystals is polarized at an angle as close as possible to any value of $(2n-1)\pi/4$ with respect to the polarizing beam splitter axes. If $\mathcal{R}_1\approx\mathcal{R}_2$, the sensitivity is maximized when $V_\text{out}\approx0$.  Defining $\phi_0=\phi-\pi/4$ for convenience, the signal when the polarization has been rotated by $\delta\phi$ is $V_\text{out} = V_0 + V_\text{max}\sin[2(\phi_0+\delta\phi)]$.

%% file: sections/4.TheHardware.tex
\section{The magnetometers}
\label{sec:hardware}
Given the precision required in the determination of the magnetic field for the \amu measurement, and the particular conditions in which these measurements had to be taken, the collaboration decided to build two different and complementary devices to have a redundancy in the observed values of the transient magnetic fields as anticipated in Section \ref{sec:intro}.
In order to measure the transient variations of the (vertical) magnetic field in the region of the kickers, the field sensor, i.e. the Verdet crystal, has to be placed inside the vacuum chamber, in between the kicker's plates in the central region of the kicker itself. Then, a laser beam of controlled polarization has to be sent through the crystal along its main axis, and its polarization analyzed after passing  through the crystal. This process has to comply with the requirement that no magnetic material can be inserted into the storage ring, due to the strong static magnetic field, i.e. photodiodes and other electronics cannot be placed inside the vacuum chamber.
Although both systems are based on the same physical principle,
they experience different systematics and noise effects due to the distinct characteristics of their optical setups. General parameters for the free-space laser magnetometer and the fiber magnetometer are provided in Table \ref{table:GeneralParameters}, and discussed further in subsequent subsections.

\begin{table}[ht!]
    \centering
    \caption{\label{table:GeneralParameters}General parameters for the free-space laser magnetometer and the fiber magnetometer.}
    \begin{tabular}{|c|c|c|}
    \hline
         & Free-Space Magnetometer & Fiber Magnetometer \\ \hline
        Laser Wavelength & 639 nm & 405 nm \\ \hline
        Verdet Constant & 132 rad/(T$\cdot$m) & 456 rad/(T$\cdot$m) \\ \hline
        TGG Crystal Optical Length & 64 mm & 29 mm \\ \hline
        Optical Path Length & $\sim$2000 mm & 87.5 mm (between fibers) \\ \hline
        Bandwidth & 1 MHz & 1.43 MHz \\ \hline
        Sampling Rate & 1 MS/s & 62.5 MS/s \\ \hline
        Installation Location & K3 kicker region & K1 kicker region \\ \hline
    \end{tabular}
\end{table}

%% file: sections/4.1.BreadboardPeriscope.tex
\subsection{The free-space laser magnetometer}
\label{sec:Breadboard}

\begin{figure}[htbp]
  \centering
  \includegraphics[trim={2mm 0mm 3mm 0mm},clip,width=0.67\textwidth]{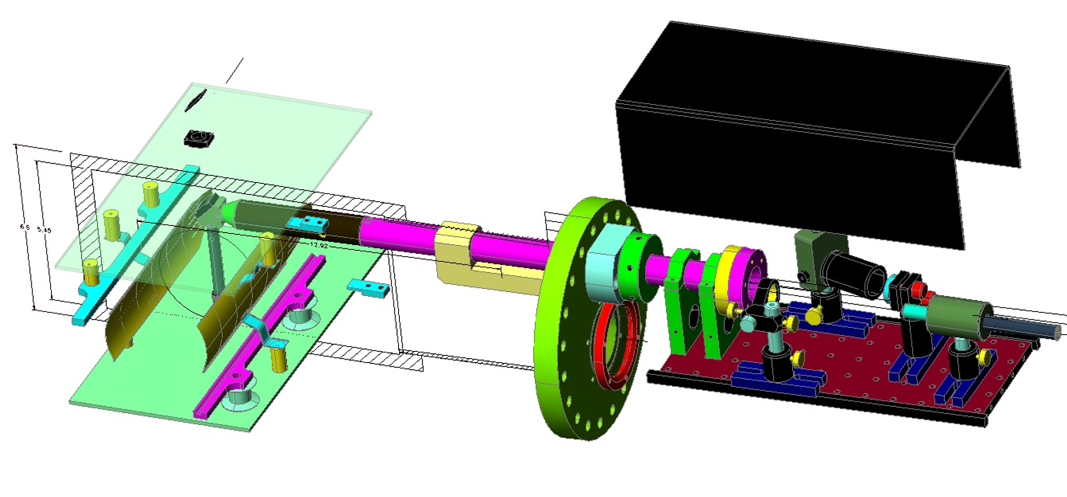}
  \hfill
  \includegraphics[trim={0mm 0mm 8mm 30mm},clip,width=0.32\textwidth]{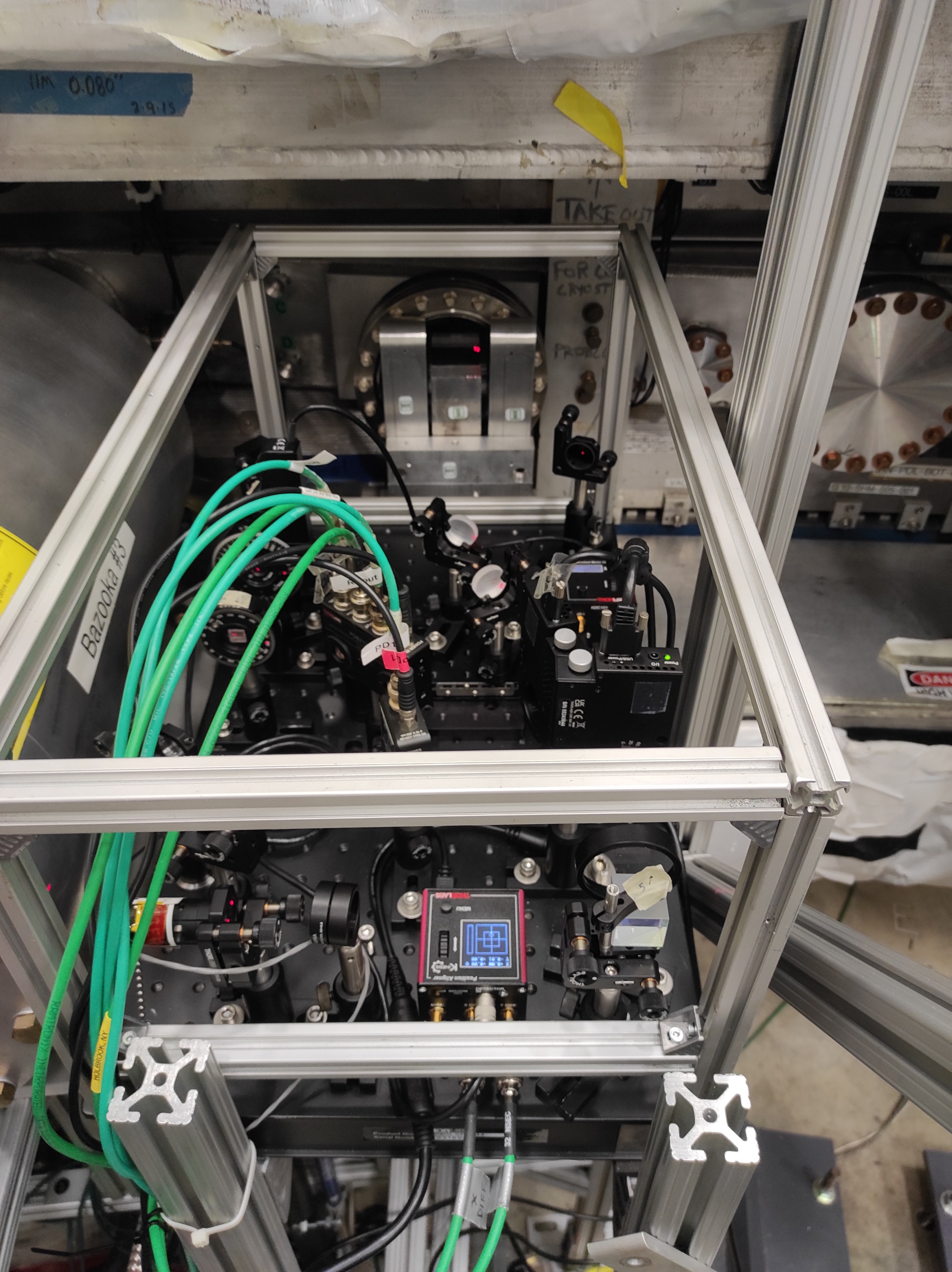}
  \caption{Left panel: schematics of the first version of the free-space laser magnetometer. Laser and optics were positioned on a small breadboard directly connected to a hollow tube entering the vacuum chamber and holding the Verdet crystal in place. The laser was placed in front of the small viewport with only few alignment capabilities. On the left side, a section of the vacuum chamber and a sketch of the kicker, with the periscope positioned in between its two metal plates. Right panel: picture of the final version of the new breadboard, positioned as close as possible to the vacuum chamber, in front of a vacuum flange. The window is partly covered by lead bricks for radiation safety and the red spot visible on it is a reflection of the impinging laser beam.}
  \label{fig:old_periscope}
\end{figure}

In a first version of the free-space laser magnetometer, the configuration chosen to perform the measurement was to enter the vacuum flange with a hollow tube  with a viewport at one end and a holder, the so-called {\it periscope}, sustaining the crystal at right angle at the other end. The laser entered the tube through the viewport, was reflected by a mirror at $45^{\circ}$ incidence into the crystal, retro-reflected at the end of the periscope and detected after exiting the chamber through the same viewport. The connection between the movable tube and the vacuum flange was vacuum-tight. The main drawbacks of this configuration (see Fig.~\ref{fig:old_periscope}) were great difficulties in the optical alignment and, most-of-all, the large amplitude of vibrations transmitted by the vacuum flange to the tube and the periscope, which introduced a large noise on the signal preventing the detection of all but the main kick.

A substantial upgrade of the system was achieved by removing the hollow tube, positioning the periscope directly inside the kicker, and mounting the laser and the optical components on an optical breadboard located close to the vacuum chamber, which was now equipped with a large glass viewport.
These modifications were implemented prior to the publication of the first measurement of the muon anomaly $a_\mu$ \cite{PRL2021}, and the corresponding results were reported in \cite{schreckenberger_fast_2021} and in \cite{PhysRevA.103.042208}.
The new setup simplified the alignment of the laser beam on the crystal and facilitated the collection of the retroreflected beam and the analysis of its polarization.

Further refinements to the system, aimed at achieving its final sensitivity, included the introduction of a \textit{bridge} to support the periscope and to mechanically decouple it from the metallic structure of the kicker, as well as the use of a quarter-wave plate to circularly polarize the laser light and directly measure spurious effects arising from mechanical vibrations of the system, as described in the next section.
The mechanical decoupling was necessary because, in the presence of the main magnetic field, the kicker structure itself was the dominant source of vibrations.

Both the bridge and the periscope structures are made of polyether ether ketone (PEEK) and assembled using nylon screws to ensure compatibility with the vacuum requirements and with the strong magnetic field and its gradients.

\subsubsection{Free-space breadboard}
\label{breadboard_description}

\begin{figure}[htbp]
  \centering
  \includegraphics[trim={0mm 0mm 0mm 18mm},clip,width=1\textwidth]{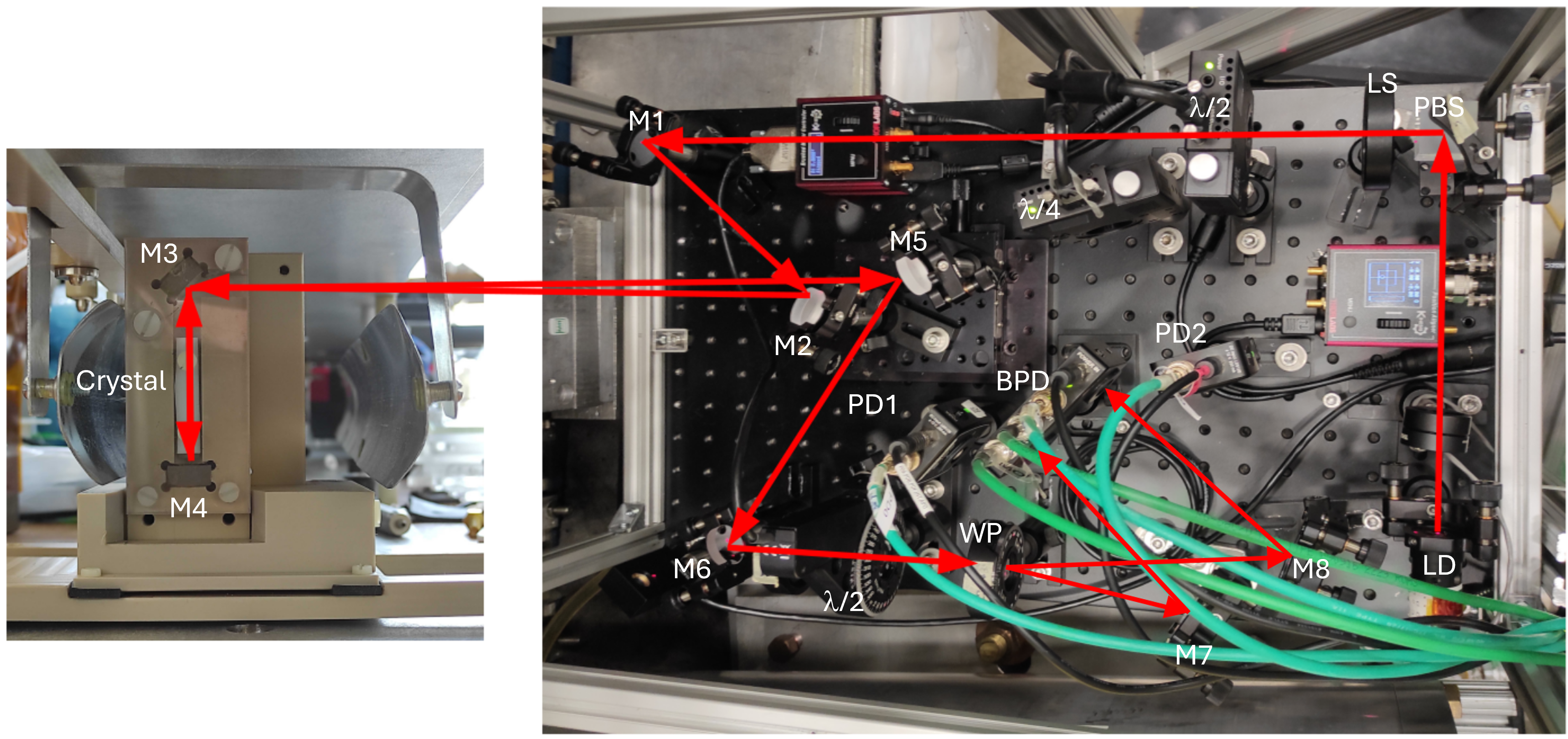}
  \caption{Right panel: top view of the breadboard with its optical elements: diode laser (DL), polarizing beam-splitter (PBS), a $1\, {\rm m}$ converging lens (LS), incoming half- and quarter-wave plates ($\lambda/2$ and $\lambda/4$),  two in-coupling steering mirrors (M1, M2), two out-coupling steering mirrors (M5, M6), polarization analyzer (half-wave plate ($\lambda/2$) and Wollastone polarizer (WP)), two steering mirrors (M7, M8) and balanced difference photodiode (BPD). The red lines represent the trajectory of the laser beam. The outcoming laser beam can alternatively be directed either onto a quadrant photodiode (not shown) to study the beam pointing stability or onto two fast photodiodes (PD1, PD2) to study the main kick. Left panel: side view of the periscope inside the kicker. The laser beam is directed by a $45^\circ$ mirror (M3) into the Verdet crystal and reflected back (M4), thus doubling the total Faraday effect. In the setup, the breadoard is horizontal, i.e. rotated by $90^\circ$ with respect to the periscope. }
  \label{fig:beadboard}
\end{figure}

All optics, except the last two mirrors and the Verdet crystal, were assembled on a small ($40\, \mathrm{cm}$ by $55\, \mathrm{cm}$) optical breadboard (see Fig.~\ref{fig:beadboard}, right panel). This was placed as close as possible to the vacuum chamber, in front of the viewport facing the kicker (see Fig.~\ref{fig:old_periscope}, right panel). The laser source was a laser diode at $639\, \mathrm{nm}$ (Newport, LQC639-30C) with output power reduced for safety reasons to $5\, \mathrm{mW}$. Its output polarization, already linear at the source, was further cleaned by a polarizing beamsplitter cube (Thorlabs, PBS201). The polarization of the incoming beam could be changed by means of a half-wave plate and quarter-wave plate prior to entering the vacuum chamber. After passing the Verdet crystal, the retro-reflected laser beam was steered into a polarimeter composed of a half-wave plate, a Wollaston prism (Thorlabs, WP10) and a balanced photodiode (Thorlabs, PDB210A). Alternatively to the polarimeter, the reflected laser beam could be sent into a quadrant photodiode (Thorlabs, PDQ80A) to monitor beam pointing stability due to mechanical vibrations.

As described in Sec.~\ref{sec:measurement_principle}, the measurement involves a linearly polarized laser beam that is sent through a Verdet crystal where, in presence of a longitudinal magnetic field, the polarization axis of the light is rotated. This rotation angle is detected with the polarimeter. As in our case this longitudinal magnetic field is the sum of the very large static magnetic field of $1.45\, {\rm T}$ and of a transient part, composed of a very fast kick and a very weak eddy current response ($\sim$ \SI{20}{mG} amplitude and $\sim$ 300~$\mu$s duration), the main rotation of the polarization, nearly $4\pi$ in our case, is due to the static field, while the effects of the transients are only a small perturbation of order microradians on top of that.
In the setup, the two incoming half- and quarter-wave plates are used to produce a polarization as linear as possible on the crystal, as out-of-the-plane reflections on the 4 incoming mirrors may alter it. They can also be used to switch from a linear polarization, where the Faraday effect is maximum, to a circular one, where it should be zero, and thus subtract all spurious effects. The outcoming half-wave plate is used to rotate the polarization before the polarimeter to subtract the rotation due to the static field, balance the light on the differential photodiodes and use the full amplification of the difference signal without saturating it. All three waveplates could be remotely controlled during kicker operation in order to optimize in real time the detected signal.
Although the bandwidth of the polarimeter was in the MHz range, two independent faster photodiodes (Thorlabs, PDA10A2, 150 MHz bandwidth) were employed to detect the main kick alone. Finally, studies of beam pointing vibrations could be performed by manually moving the outcoming laser beam into a quadrant photodiode, and correlating them with the noise observed in the polarimeter signal. All signals coming either from the balanced photodiode (2 signals + 1 amplified difference) or from the two fast photodiodes were recorded with a digital oscilloscope (Picoscope, mod. 5444D) operated remotely.

\subsubsection{Free-space periscope}
\label{periscope_description}

\begin{figure}[htbp]
  \centering
   \includegraphics[width=0.5\textwidth]{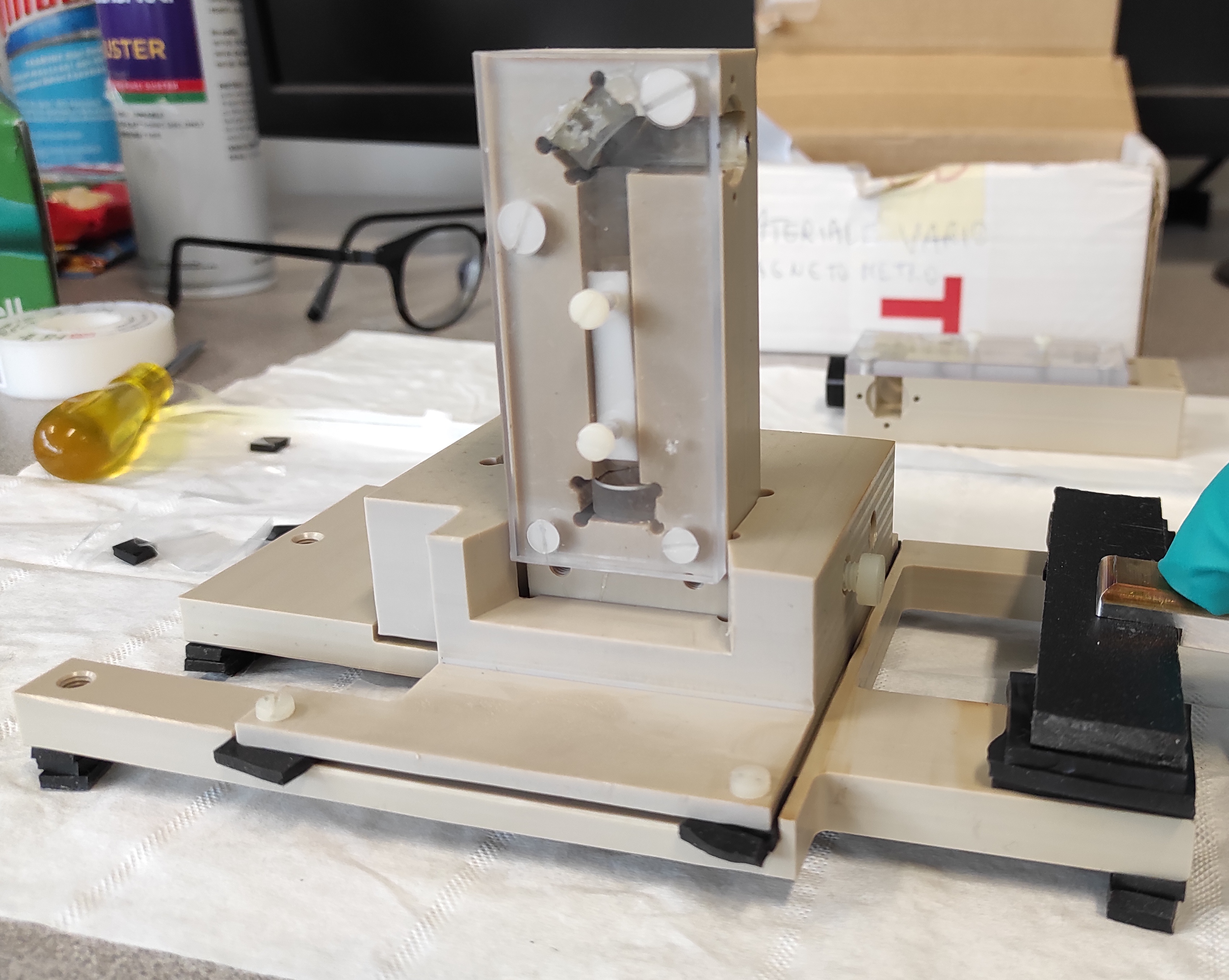}
  \includegraphics[width=0.6\textwidth]{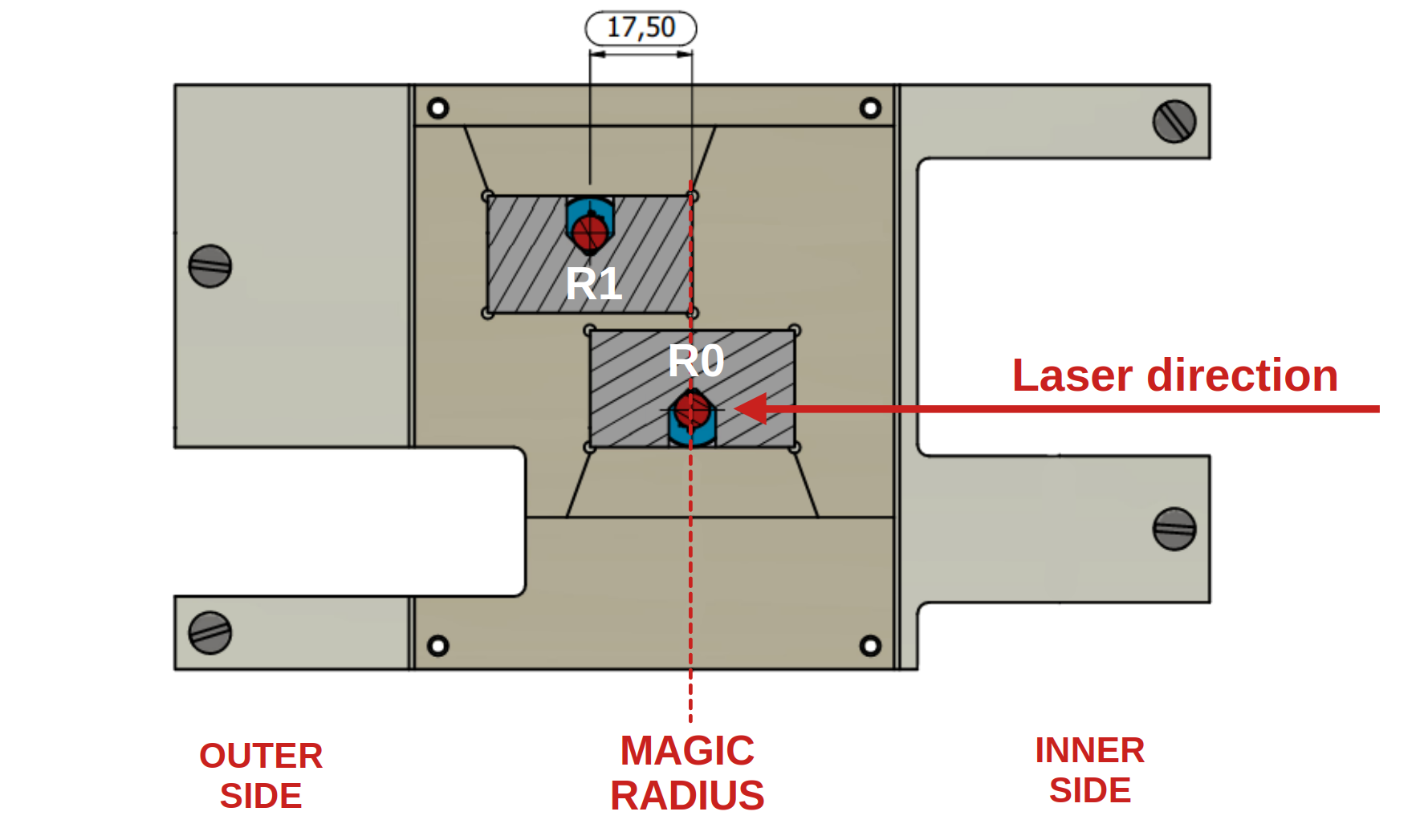}
  \caption{Upper panel: picture of a single periscope supported by the bridge. From the plexiglas window a first $45^{\circ}$ mirror, the Verdet crystal and the retro-reflecting mirror are visible. A sorbothane layer is interposed between the bridge and the periscope's holder. Lower panel: top view schematics of the double periscope system. Two periscope are simultaneously present, one positioned at the magic radius $R_0$ and one $17.5\, {\rm mm}$ apart at $R_1$. Two large apertures on each side of the bridge allow for its positioning inside the kicker. The bridge could be clamped to the lower internal surface of the vacuum chamber.}
  \label{fig:periscope}
\end{figure}

The periscope is a rectangular box firmly accomodating two dielectric, $0.5\, {\rm inch}$, mirrors (Thorlabs, BB05-E02) and a TGG crystal ($32\, {\rm mm}$ long, $6\, {\rm mm}$ diameter, $132\, \mathrm{rad/(T\cdot m)}$ Verdet constant at 639 nm), as shown in the upper panel of Fig.~\ref{fig:periscope}. The laser beam entered on one side of the periscope, was  retro-reflected and outcoupled almost collinearly, after traversing the Verdet crystal twice, thus doubling the Faraday rotation. Two such devices were realized and, for some measurements, they were simultaneously placed inside the kicker at different radial positions (see Fig.~\ref{fig:periscope} lower panel). Nevertheless, manual re-alignment of the incoming laser beam was necessary to switch from one periscope to the other. The periscope holder was in turn secured to the bridge, the latter being clamped to the vacuum chamber without touching the kicker's structure. Sorbothane layers were used to further decouple the periscope from the environment.

%% file: sections/4.2.FiberMagnetometer.tex
\subsection{The fiber optic Faraday magnetometer}
\label{sec:Fiber}

Unlike the free-space laser magnetometer which uses mirrors and windows, the fiber optic Faraday magnetometer uses fiber optic cables to transport light into and out of the storage ring vacuum. This approach was intended to reduce noise from mechanical vibrations in the storage ring. In previous measurements with free-space magnetometers, vibrations triggered by each kicker pulse would introduce noise by disrupting mirror alignment and reducing the light transmitted to photodiodes. The impact of vibrations on alignment is more severe when the laser has a longer path length. Incorporating fiber-optic cables for entry and exit from the storage ring preserves the alignment along those distances, as the fiber ends are fixed in place at the laser and at the photodiodes. This reduces the effective free space path length to only the distance between those fibers, where the light leaves the fibers to pass through the dielectric crystals.

Another motivation for fiber optics was reduced setup time. With fiber optics, fiber alignment could be performed during magnetometer construction and secured permanently. The fiber magnetometer could then be set up in the Muon \gm storage ring within a single day, and the setup time did not need to be repeated when moving to alternate measurement locations, allowing for significantly greater time dedicated to data collection during each measurement period.

The initial version of the fiber magnetometer is described in \cite{PhysRevA.103.042208}, together with the results of the first campaign of data taking used to determine the effect of the transient field on $a_\mu$ in the first publication \cite{PRL2021}.

\subsubsection{Fiber periscope}

\begin{figure}[ht!]
\centering
\includegraphics[width=\textwidth]{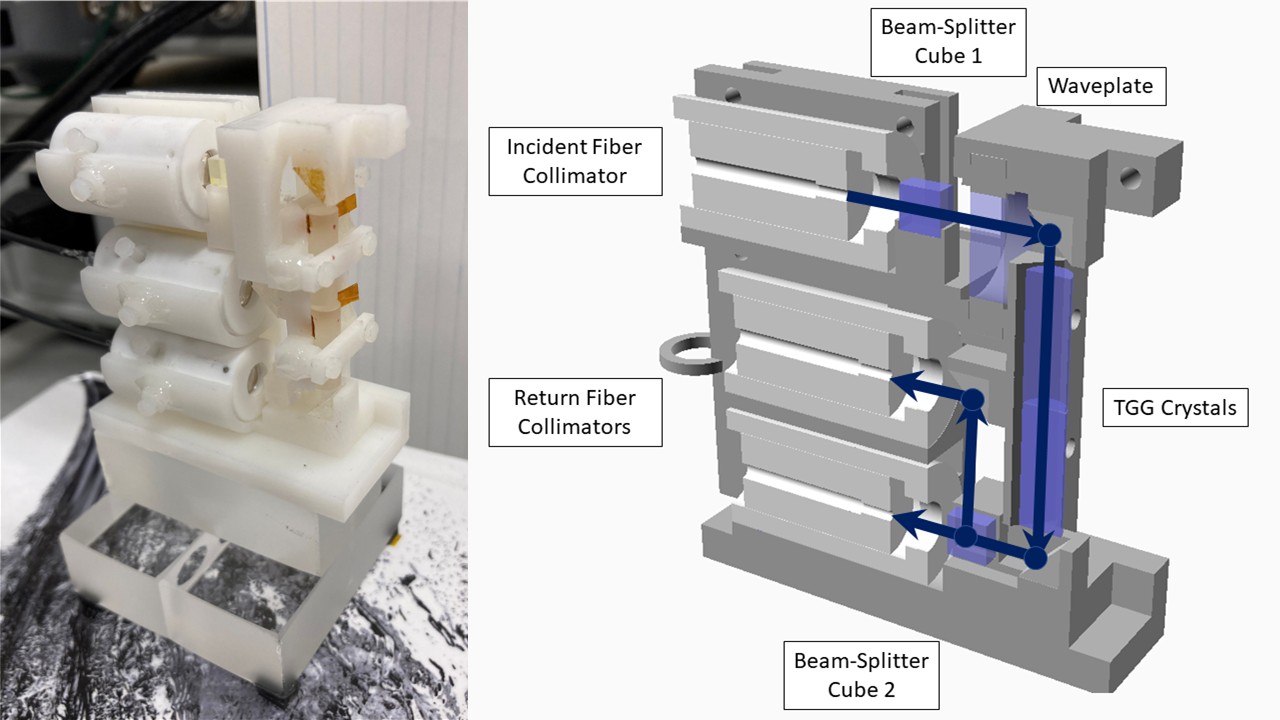}
\caption{Left panel: Photograph of fiber periscope. Right panel: Fiber periscope cross-section diagram with a sketch of the path followed by the laser light.}
\label{fig:FiberPeriscopePhotoAndCrossSection}
\end{figure}

The primary design complication introduced by fiber optics was that laser light loses collimation and polarization when transmitting through a fiber-optic cable. Due to this, the design for the Fiber Optic Faraday Magnetometer required both re-polarization of the light inside the fiber periscope, and splitting of the light after Faraday rotation into two polarization components collected by two distinct return fiber optics. To incorporate these requirements, the fiber periscope included a series of additional optical elements beyond what was included in the free-space periscope. The fiber periscope is pictured, alongside a cross-sectional diagram, in Figure~\ref{fig:FiberPeriscopePhotoAndCrossSection}.

Figure~\ref{fig:FiberPeriscopePhotoAndCrossSection} illustrates a walkthrough of the optical elements involved in the fiber periscope. Beginning from the incident fiber-optic cable, light enters the periscope unpolarized and uncollimated. The incident fiber's ferrule end is held at the \SI{4}{mm} focal distance of the first collimating lens, which re-collimates the light. The first beam-splitter cube re-polarizes the light by transmitting the horizontal p-polarization component while ejecting the vertical s-polarization component. The half-wave plate rotates the light's polarization to an initial angle calculated for optimal magnetometer sensitivity to small kicker transient fields atop the large \SI{1.45}{T} storage ring magnetic field. Mirrors direct the light through a pair of vertical dielectric TGG crystals, with total length 29 mm and Verdet constant 456 rad/(T$\cdot$m), where Faraday rotation occurs when in the presence of a magnetic field. A second beam-splitter cube divides the light again into p- and s-polarization components, with both beams directed into and collected by focusing lenses, which focus the beams into two return fiber-optic cables. Dimensions for the periscope and parameters for the optical elements were chosen to ensure that the beam diameter would remain small enough across the 87.5~mm optical path through the periscope to be fully collected by the two return fibers.

The main body of the fiber periscope was constructed from a plastic resin using SLA 3D-printing. The collimators and TGG crystals were secured to the main body using nylon bolts, to allow for removal and replacement in case of damage, while permanent elements such as the beam-splitter cubes and half-wave plate (after angle optimization) were affixed using vacuum-safe epoxy. The periscope also included a foundation made from glass and sorbothane, visible in Figure~\ref{fig:FiberPeriscopePhotoAndCrossSection}, designed to lower the structure's center of gravity for stability in the kicker-region measurement environment.

\begin{figure}[ht!]
\centering
\includegraphics[trim={0mm 200mm 0mm 50mm},clip,width=\textwidth]{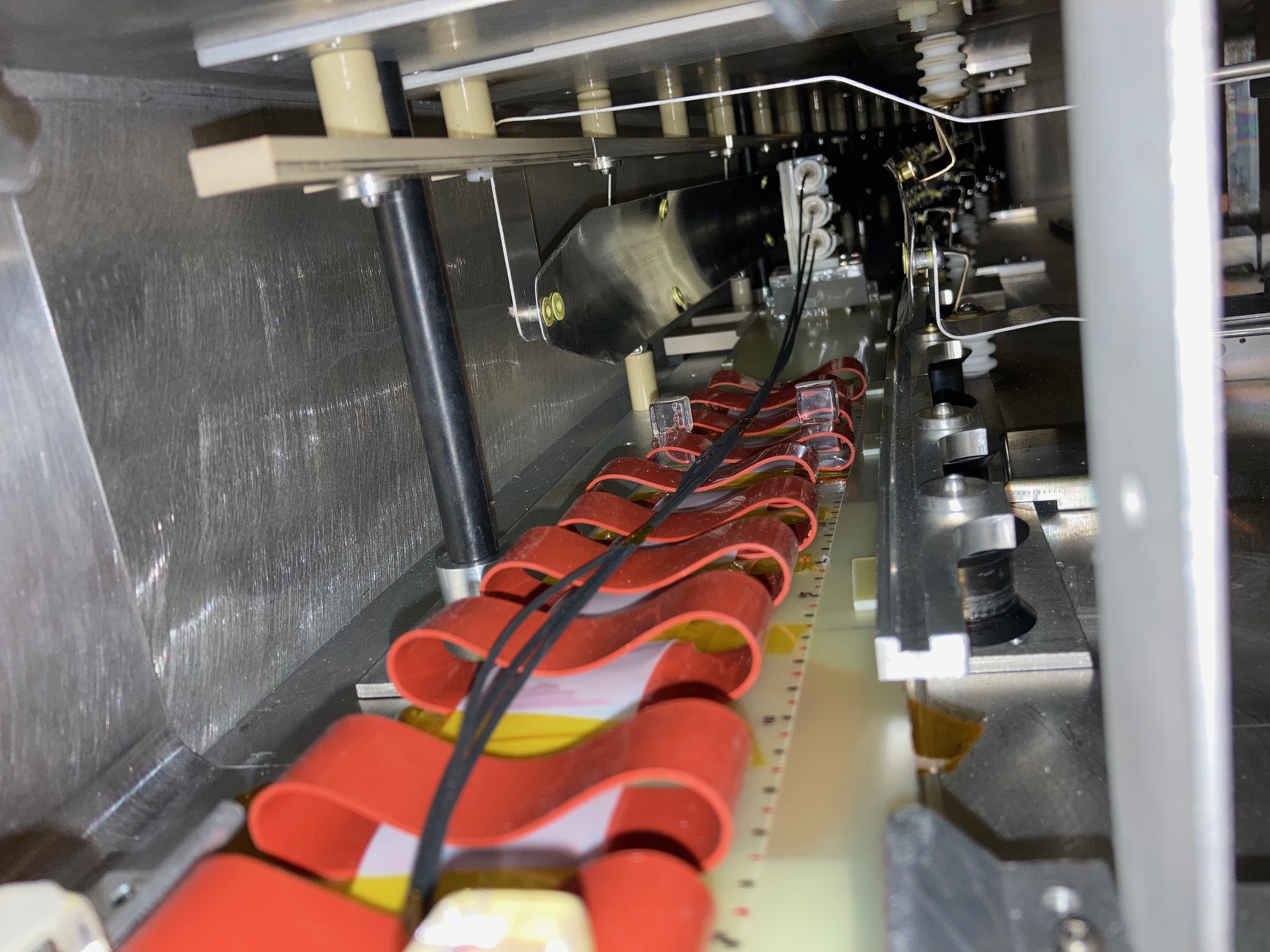}
\caption{The fiber support sheet, important  for noise reduction, during installation in the kicker region.}
\label{fig:FiberSupport}
\end{figure}

During measurements, the periscope was installed atop a PEEK bridge designed to span across the bottom of the kicker cage without contact, isolating the periscope from cage vibrations which occur in response to each kicker pulse. The bridge included alignment grooves for installing the periscope at multiple possible radial positions. A fiber support sheet was additionally constructed and installed. As shown in Figure~\ref{fig:FiberSupport}, this sheet used ten silicone bands atop a G-10 garolite platform to cushion the incident and return fiber-optic cables along the path through the kicker cage, extending from the installation port to the measurement location. The fiber support sheet proved particularly impactful in reducing vibration noise, allowing the fiber magnetometer to achieve its sensitivity goals.

\subsubsection{Fiber-optic cables and flange}

The fiber magnetometer used seven fiber-optic cables to transport light during measurements in the Muon \gm storage ring. The incident light path consisted of three cables using Thorlabs FG105LCA multimode fiber with core diameter 0.105 mm and numerical aperture 0.22. The two return light paths consisted of two cables each, using Thorlabs FP400URT multimode fiber with core diameter 0.400 mm and numerical aperture 0.5. Consecutive fibers were connected ferrule-to-ferrule using Thorlabs ADAL1 and ADAF1 fiber interconnects (visible in Figure~\ref{fig:fiberflange}). Narrow parameters were chosen for the incident fibers in order to minimize the light's divergence angle when traveling through the periscope, while wide parameters were chosen for the return fibers to ensure that all light could be collected after the focusing lenses.

\begin{figure}[ht!]
\centering
\includegraphics[width=\textwidth]{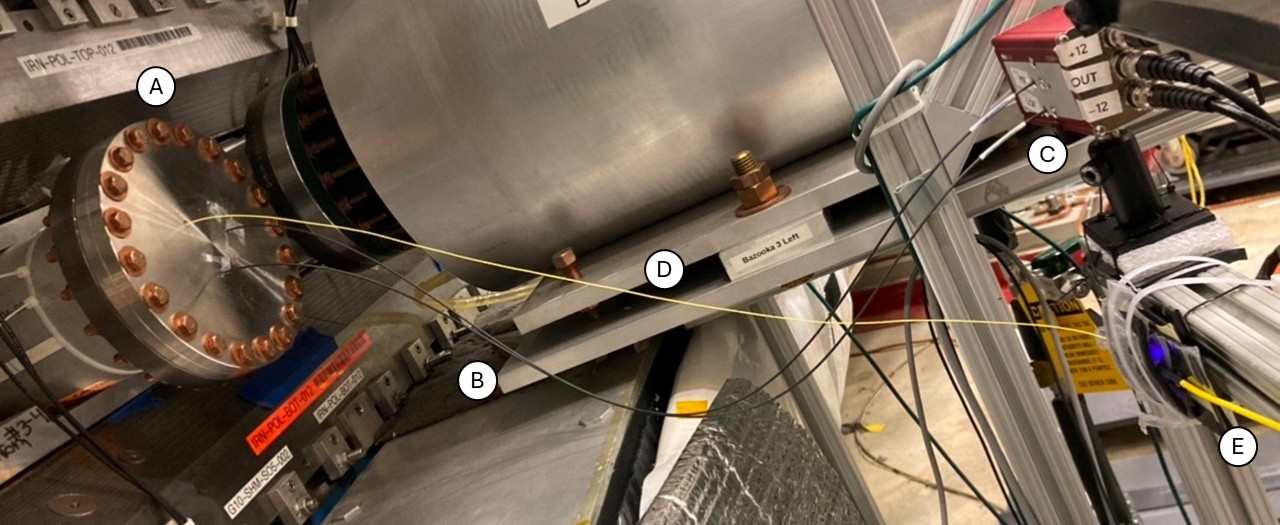}
\caption{The modified ConFlat flange (A), and its fiber connections. The black-jacketed return-path cables (B) connect to the detector module (C). The yellow-jacketed incident-path cable (D) connects to another incident-path cable (E), which extends out of frame to the laser enclosure several meters away (shown in Figure~\ref{fig:LaserSetup}).}
\label{fig:FlangeFibersPhoto}
\end{figure}

To cross between air and the storage ring vacuum, a ConFlat flange was modified to function as a fiber feedthrough. Three holes were drilled through the flange, and fiber-optic cables from the incident and return paths were inserted through the holes and sealed with TorrSeal. Though great care was required during transport and installation to avoid damaging the flange fibers, this flange proved to be vacuum-tight and sturdy across each installation period of fiber magnetometer measurements. The flange and its fibers are pictured in Figure~\ref{fig:FlangeFibersPhoto}.

\subsubsection{Fiber-coupled laser breadboard}

\begin{figure}[ht!]
\centering
\includegraphics[width=0.57\linewidth]{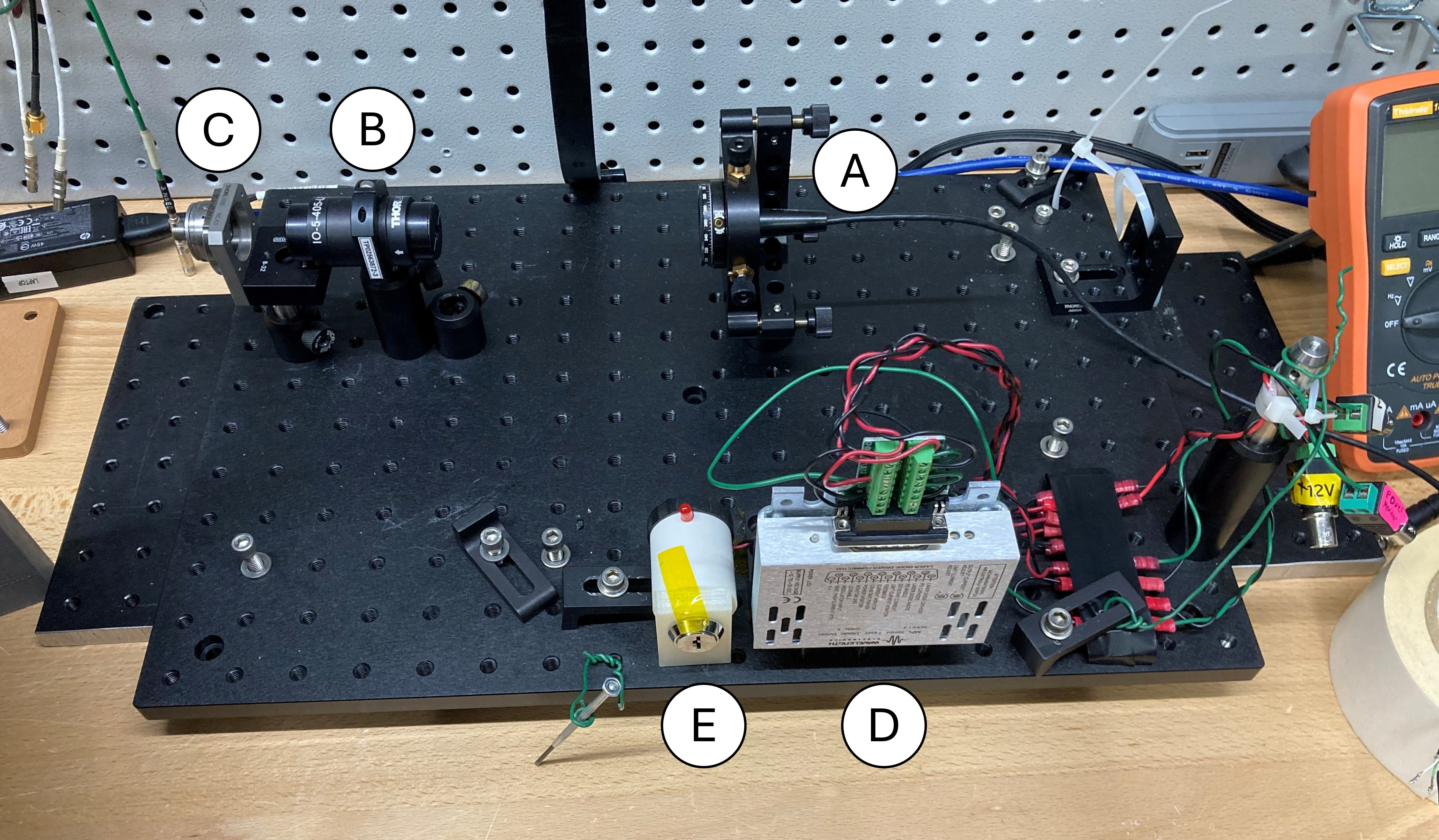}
\includegraphics[width=0.42\linewidth]{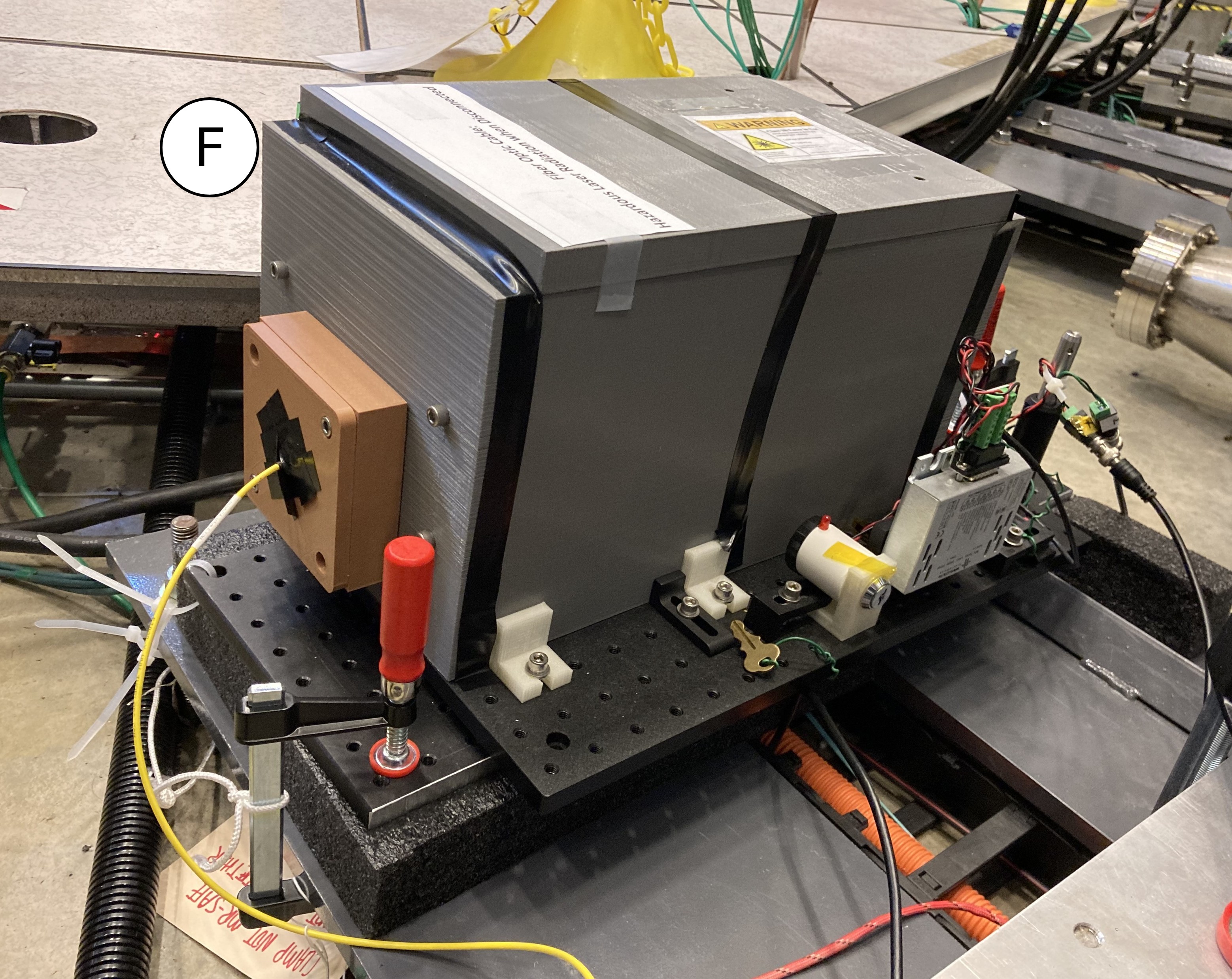}
\caption{Laser breadboard for the fiber magnetometer, pictured with and without the safety enclosure. Components: A) Laser. B) Faraday isolator. C) Fiberport. D) Current controller. E) Activation key. F) Safety enclosure.}
\label{fig:LaserSetup}
\end{figure}

The laser and external optical elements for the fiber magnetometer were assembled on an optical breadboard, pictured in Figure~\ref{fig:LaserSetup}. A Thorlabs DL5146-101S laser diode provided a beam with wavelength 405 nm; laser power was controlled by a Wavelength Electronics MPL250 current controller and was typically set to 30 mW. A Thorlabs IO-5-405-LP Faraday isolator was installed to prevent back-reflections from damaging the laser or introducing noise in the laser output. An adjustable Thorlabs PAF2P-11A Fiberport assisted in coupling the laser into the first incident fiber-optic cable with maximum coupling efficiency.

Due to the inclusion of the magnetic Faraday isolator, this optical breadboard was installed several meters away from the storage ring, where it could not become a projectile hazard. Additionally, in accordance with Fermilab laser safety protocols, the breadboard and fiber connector were sealed inside an opaque safety enclosure during use, and the laser required a key for activation.

\subsubsection{Fiber-coupled detector}

\begin{figure}[ht!]
\centering
\includegraphics[width=0.7\textwidth]{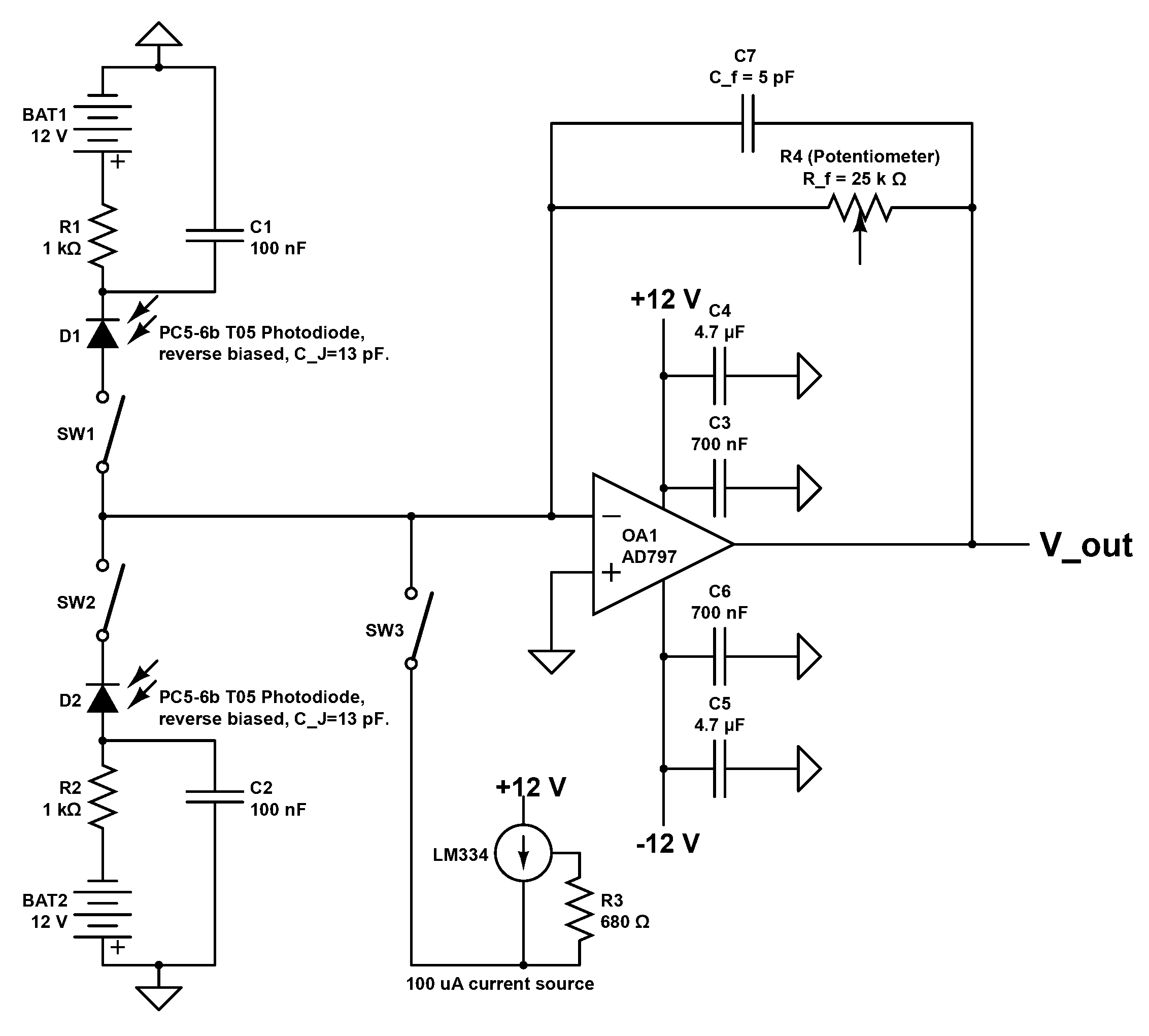}
\caption{Circuit diagram for the fiber magnetometer's transimpedance amplifier. Two switches in the circuit allowed for either photodiode to be optionally disabled, for troubleshooting. A third switch enabled a 100 microamp test current for checking the resistance of the potentiometer.}
\label{fig:TIA_Circuit}
\end{figure}

Signals from the fiber magnetometer were measured using a detector module containing two PC5-6b TO5 photodiodes and a custom transimpedance amplifier (TIA) circuit, inside a Thorlabs EED4011 aluminum enclosure modified to connect to the return fiber-optic cables from the flange. The TIA circuit amplified the difference current between the two photodiodes and created the desired output voltage signal while maintaining a bandwidth of 1.43 MHz. Both photodiodes were reverse-biased by 12-volt batteries in order to lower their junction capacitance, to ensure TIA stability. Output signals from the TIA were recorded using a PicoScope 5243D digital oscilloscope. The detector module is pictured in Figure~\ref{fig:FlangeFibersPhoto}, and a circuit diagram for the TIA is provided in Figure~\ref{fig:TIA_Circuit}.

%% file: sections/5.OperationsCalibrations.tex
\section{Installation and operation of the instruments}
\label{sec:Operations}

Installation and operation of all devices in the Muon \gm Experiment hall required careful planning due to the unique combination of hazards associated with the muon storage ring systems. We begin by briefly describing some procedures necessary for safely installing and operating both magnetometers, which influenced the design of both systems.

\paragraph{Magnetic Fields}
The installation, operation, and adjustments occurred in two distinct regions based on the magnetic field hazard zones associated with the field strength when the magnet was powered. The tile floor in the center of the storage ring, accessible by the only staircase into the ring, defines a safe area where the strength of the magnetic field is always $<5$~G. The primary control computers, delay generators, and other large electronic components were installed in this $<5$~G region. Moving radially outward from the center of the ring, the step down onto the concrete floor approximates the 5~G line and represents moving into the region where, when the magnet was powered, significant magnetic fields up to 1.45~T may exist. Installation of equipment in the $>5$~G region was always performed with the storage ring magnet power supply locked off. Before the magnet power supply was unlocked to prepare for the power up procedure and at all times during magnet-on operations, ferromagnetic materials, for example both groups' laser enclosures, were firmly tied down. The magnetometers and installation procedures were designed such that post-installation adjustments requiring manipulating ferromagnetic materials would be done in the $<5$~G region and operations in the $>5$~G region could be done largely without tools or with nonferromagnetic tools.

\paragraph{Radiation}
Though the kicker magnetometer measurements were always performed in beam-off periods, the kicker and electrostatic quadrupole systems of the storage ring are themselves considered radiation generating devices due to the possibility of production of X-rays when high-power sparks occur in vacuum. The aluminum walls of the storage ring vacuum chamber are generally thick enough to absorb these X-rays, but thinner walls exist near the calorimeters to allow the experiment's decay positrons to pass through unimpeded. Installation of the kicker magnetometers required pulling the nearby calorimeters back for access to the vacuum chamber, so extra aluminum shielding was placed in each removed calorimeter's place. The free-space laser magnetometer used a glass viewport instead of an all-aluminum ConFlat (CF) flange, necessitating extra aluminum shielding around that port.

%% file: sections/5.1.OperatingBread.tex
\subsection{Operating the free-space laser magnetometer}
\label{sec:OperatingBread}

\subsubsection{Installation and alignment}

The free-space laser magnetometer is composed of: 1) a breadboard with the laser and all the optics, described in Sec.~\ref{breadboard_description}, placed on a stage in front of a the kicker's glass viewport,  2) a bridge with two periscopes, described in Sec.~\ref{periscope_description},  placed between the kicker's plates inside the vacuum chamber, and 3) all control electronics and power supplies, placed on a table on the false floor.\\

The laser and the optical components on the breadboard were placed, pre-aligned and tested together with a periscope in a mock-up setup in a different laboratory. They were finally taken into the experimetal hall and installed. For the bridge and periscopes installation, the main vacuum chamber had to be opened and, once the components installed, pumped down again until a pressure value low enough to allow the firing of high-voltage kicker's pulses. Installation of the bridge and the periscopes was through a ConFlat CF100 glass viewport that had to be dismounted, together with part of the kicker's plate. This installation was particularly delicate due to small space and mechanical constrants. The whole operation of dismounting, installing, pumping down and aligning the laser took almost half a day. Several tries were necessary before obtaining a satisfactory positioning of the periscopes inside the kicker with vibrations reduced to a minimum. This was obtained with the bridge clamped to the floor of the vacuum chamber, and the periscopes fixed to the bridge with screws and sorbothane layers, decoupled from both the kicker's plates and the ceiling of the vacuum chamber.\\

Once the periscope was placed inside the vacuum chamber, we started aligning the laser beam on one of the two periscopes, most of the time on the one positioned at the magic radius $R_0$. The alignment procedure was quite easy thanks to the two steering mirrors available on the optical breadboard, but had to be refined until the pump down was complete because the periscopes underwent small movements while the pressure was dropping. Special care had to be taken in order to keep the laser beam as centered as possible on the different optical elements, especially on the mirrors in the periscope, to prevent the beam being cut while vibrating. A change in the beam shape and intensity would reflect in the quality of the signal.\\

The fine tuning of the alignment could be performed with the kicker firing and the magnetic field on, although extreme care was necessary in these conditions. For normal data taking in  various operating conditions, no operators were present in the experimental hall, to guarantee stationary  conditions. All settings of data taking, such as length of records, sampling rate, averaging time, as well as changes of the laser polarization through the 2 half-wave and the quarter-wave plates could be controlled remotely.

\subsubsection{Free-space data acquisition}\label{sec:acquisition}

Data collection for the free-space laser magnetometer was performed with a PicoTech digitizer (PicoScope 5444D) capable of sampling up to four channels with an analog bandwidth of 200 MHz and a maximum digitization rate of 1 GS/s at 8-bit resolution. For the regular transient measurements, the sampling rate was set to 2 MS/s at 12-bit resolution for 100 ms long waveforms, containing a train of 8 kick pulses. Later acquisitions were performed at 1 MS/s and a 500 ms long waveform to measure the magnetic field perturbations between two consecutive 8-kick trains. Using the maximum available digitizer memory, $\sim$200 waveforms are accumulated over few minutes and averaged before the data is written on disk. Hundreds of such files are collected over a single data campaign lasting up to 24 hours. The data is calibrated, time-aligned, and finally averaged to maximize statistical power.\\

The acquisition trigger was provided by the experiment accelerator trigger, accurately delayed with a waveform generator to occur few ms before the first kick pulse. While the trigger jitter was almost negligible, all waveforms have been re-aligned at the analysis level with a signal threshold.\\

The magnetometer was equipped with three remotely operated wave plates: a half-wave plate and a quarter-wave plate for the outgoing laser beam, and a half-wave plate for the returning beam. The digitizer virtual monitor was used to get live feedback when operating the wave plates.

\paragraph{Waveform smoothing}
\label{sec:smoothing}

\begin{figure}[!ht]
    \centering
    \begin{subfigure}{0.53\textwidth}
        \centering
        \includegraphics[width=\textwidth]{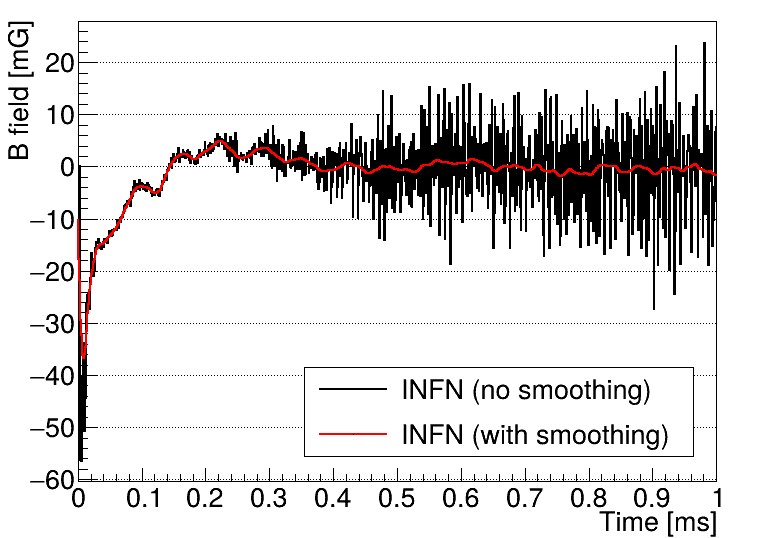}
        \caption{}
    \end{subfigure}\hfill
    \begin{subfigure}{0.47\textwidth}
        \centering
        \includegraphics[width=\textwidth]{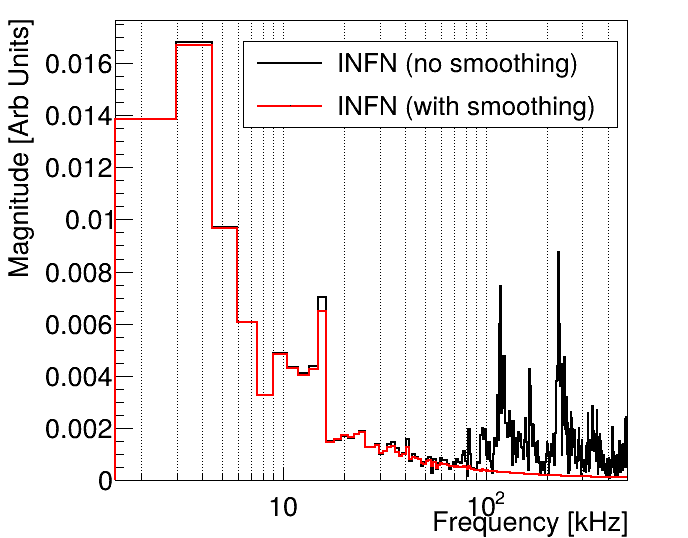}
        \caption{}
        \label{fig:smoothing_fft}
    \end{subfigure}
    \caption{(a) Comparison of the magnetic transient with (red) and without (black) a triple kernel smoothing algorithm applied. (b) Comparison of the respective FFT spectrums.}
    \label{fig:smoothing}
\end{figure}

The magnetic transient measurements show various oscillations spanning frequencies from few kHz to 500 kHz. Some of these high-frequency oscillations make it difficult to visualize the underlying transient trend and a smoothing algorithm has been used to suppress them while maintaining the shape of the transient with good fidelity. Figure \ref{fig:smoothing} shows the result of applying a triangular kernel smoothing, applied three times in a row with increasing kernel sizes of 5, 10, and 15 samples respectively, corresponding to 2.5, 5, and 7.5 $\mu$s. The algorithm shows excellent suppression of frequencies above 70 kHz (Figure~\ref{fig:smoothing_fft}) while preserving the lower frequencies and phases. This smoothing algorithm is applied to the data after all averaging, calibration, and combination operations.

\subsubsection{Free-space data calibration}\label{sec:infncalibration}

\begin{figure}[!ht]
    \centering
    \begin{subfigure}{0.62\textwidth}
        \centering
        \includegraphics[width=\textwidth]{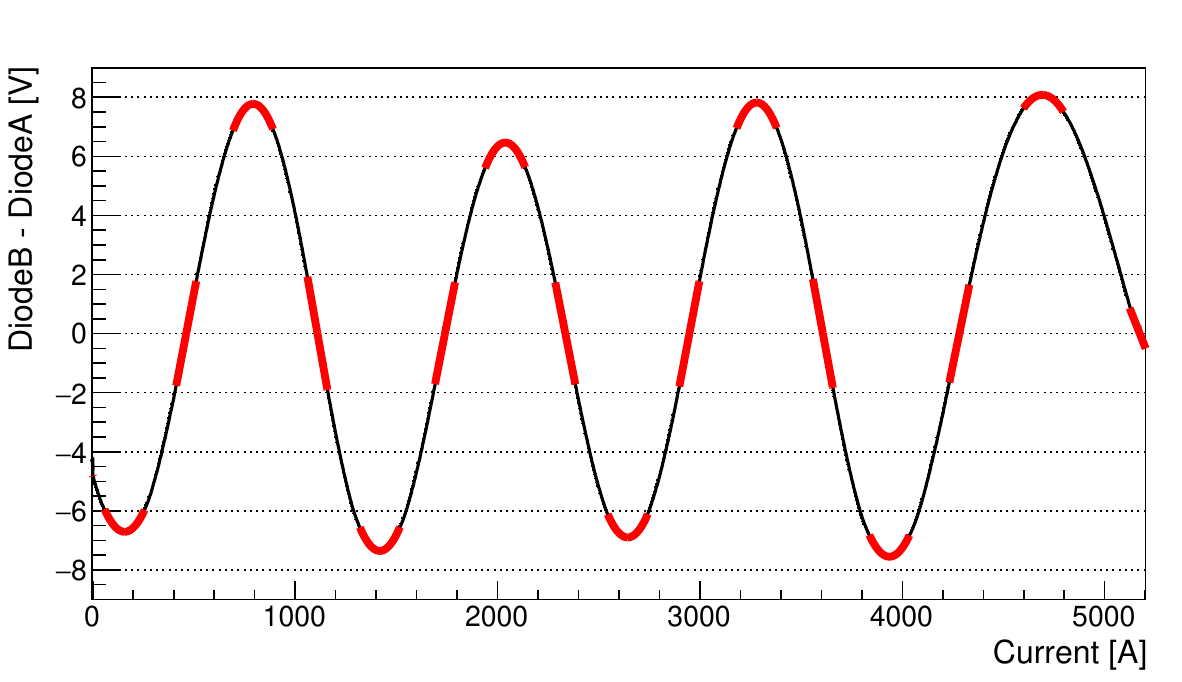}
        \caption{}
    \end{subfigure}\hfill
    \begin{subfigure}{0.37\textwidth}
        \centering
        \includegraphics[width=\textwidth]{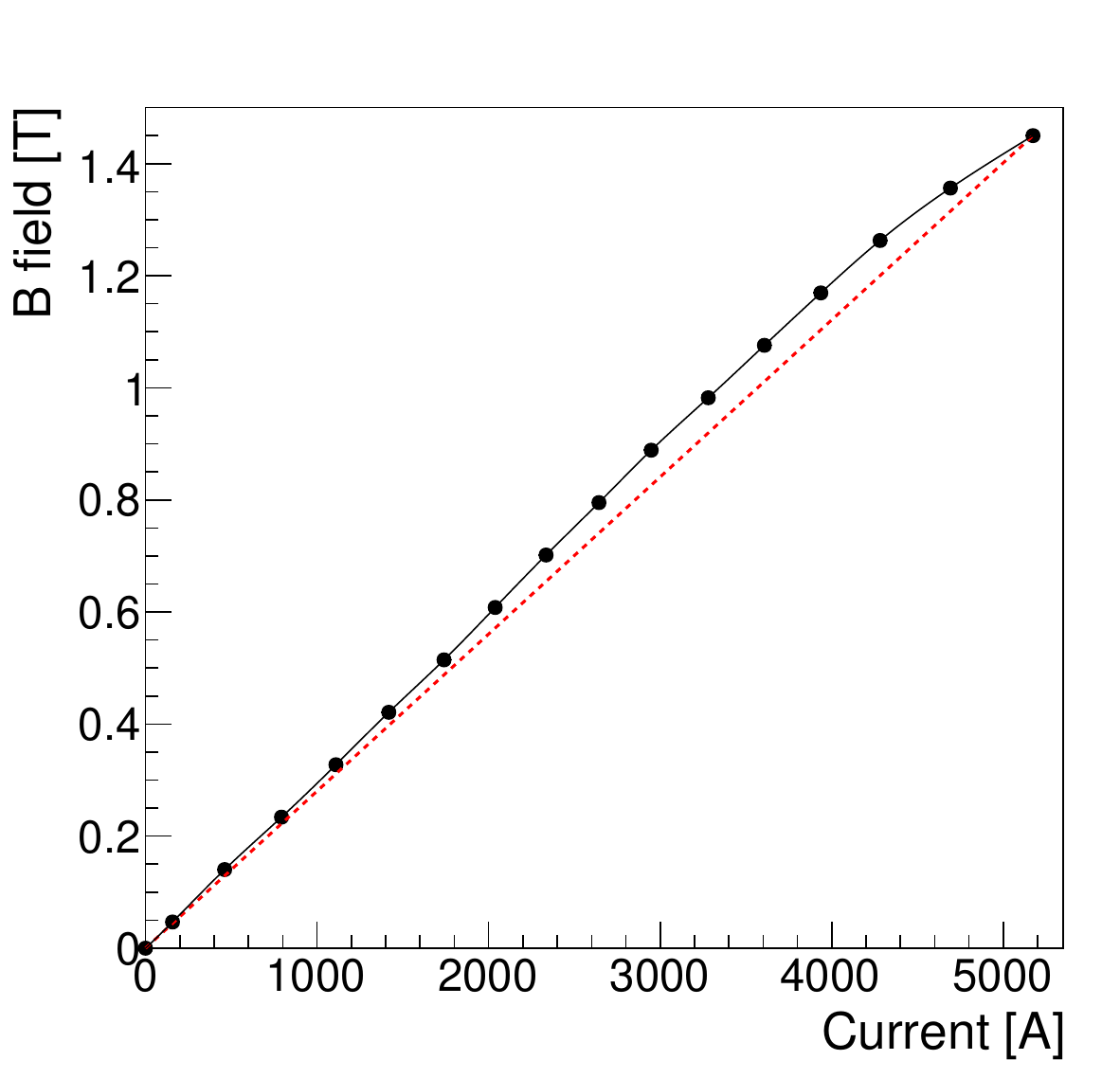}
        \caption{}
    \end{subfigure}
    \caption{(a) Linear and quadratic fits (red) to a magnet ramp down (black) to determine polarization periodicity. (b) Non-linearity measurement of the magnet field vs magnet current. Dashed red line is a visual aid to mark perfect linearity.}
    \label{fig:magnet_current}
\end{figure}

\paragraph{Absolute calibration}
The response of the balanced photodiode is calibrated by varying the main magnet field from \SI{0}{\tesla} to the operational \SI{1.45}{\tesla}. Such a magnet \textit{ramp} corresponds to varying the Faraday rotation angle from 0 rad to $\sim$4$\pi$ rad. The magnet ramp-up procedure involves increasing the magnet current at \SI{2}{\ampere/\second} rate until \SI{3000}{\ampere}, then the rate is decreased to \SI{1}{\ampere/\second} until \SI{4500}{\ampere}, and then decreased again to \SI{0.5}{\ampere/\second} until \SI{5250}{\ampere}. Finally, the magnet is ramped back down until the final setpoint of \SI{5175}{\ampere} is reached. On the other hand, the magnet ramp-down procedure is performed at a constant rate of typically \SI{1}{\ampere/\second} from \SI{5175}{\ampere} to \SI{0}{\ampere}. Given that the magnet final setpoint is always reached in a descending way and that the ramp-down can be performed at a constant rate, absolute calibrations are calculated with ramp-down measurements whenever possible, reducing effects due to magnet hysteresis. Figure \ref{fig:magnet_current} shows the difference between the two photodiodes as the magnet current is decreased in a ramp-down.\\

The absolute calibration is extracted as linear fits to the nodes, defined as the zero-crossings, of Figure \ref{fig:magnet_current}, where the slope represents the mV/mG sensitivity of the magnetometer. While the nominal magnetic field of \SI{1.45}{\tesla} is produced with a magnet current of \SI{5175}{\ampere}, any nonlinear behaviour at intermediate field values must be accounted for in order to make use of the full ramp measurement. Dedicated pick-up coils can measure the field-current relation only at the nominal full strength field value. The magnetometer data is therefore used to determine the relation across the entire current range. This is performed by finding the peaks, valleys, and nodes of the sine shape. The distance between a node and the following peak/valley determines a $\pi/4$ rotation of polarized light in the TGG crystal. Figure \ref{fig:magnet_current} (a) shows how linear and quadratic fits are performed to a ramp-down measurement to determine the field dependency across all magnet current range. A third order spline interpolation of this graph has been used to calibrate all magnet ramp measurements. After correcting for the magnet linearity, the ramp data is fitted to extract the mV-to-mG calibration factor. A linear fit is performed in a \SI{50}{\ampere} window around each node of the ramp, with the exception of the nodes at \SI{0}{\ampere} (ramp-up) or \SI{5175}{\ampere} (ramp-down) to avoid hysteresis effects. A weighted average of the node fits is then computed to determine the ramp calibration. The typical calibration uncertainty is about 3\%. The reliability of this procedure is further discussed in Section \ref{sec:unc_calibration}.

\paragraph{Laser calibration}

\begin{figure}[!ht]
    \centering
    \includegraphics[width=0.85\linewidth]{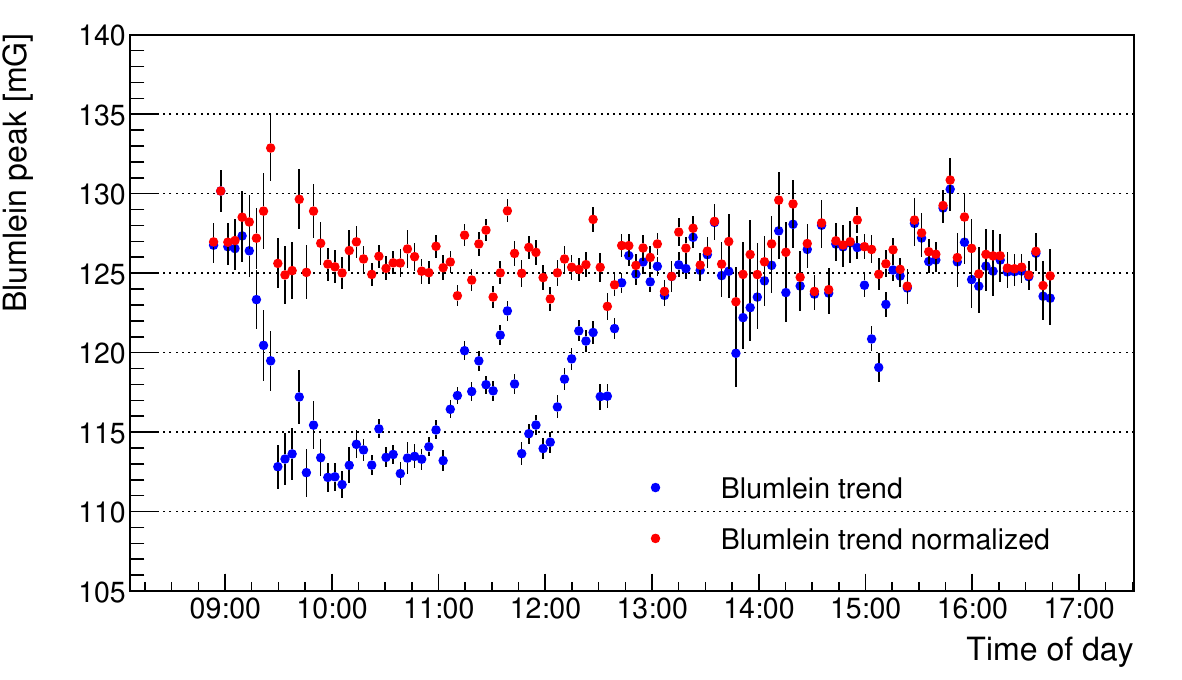}
    \caption{Amplitude of Blumlein charging-pulse signal peaks before (blue) and after (red) the normalization.}
    \label{fig:light_normalization}
\end{figure}

The signal measured by the photodiode depends on the Faraday rotation angle and the total laser intensity. Laser intensity fluctuations are corrected for by summing the two polarization components, as measured by the two independent photodiode monitors. The signal is normalized according to this sum before the data is averaged across time. While the laser intensity is observed to fluctuate by as much as 10 \% over hours of data acquisition, no significant fluctuation is observed within a single 100 ms measurement window. Figure \ref{fig:light_normalization} shows the effect of the laser normalization on the measurement of the Blumlein charging-pulse signal peaks across an 8-hour data campaign.

\subsubsection{Vibration cancelling technique}

\begin{figure}[htbp]
    \centering
    \begin{subfigure}[b]{0.60\textwidth}
        \centering
        \includegraphics[width=\textwidth]{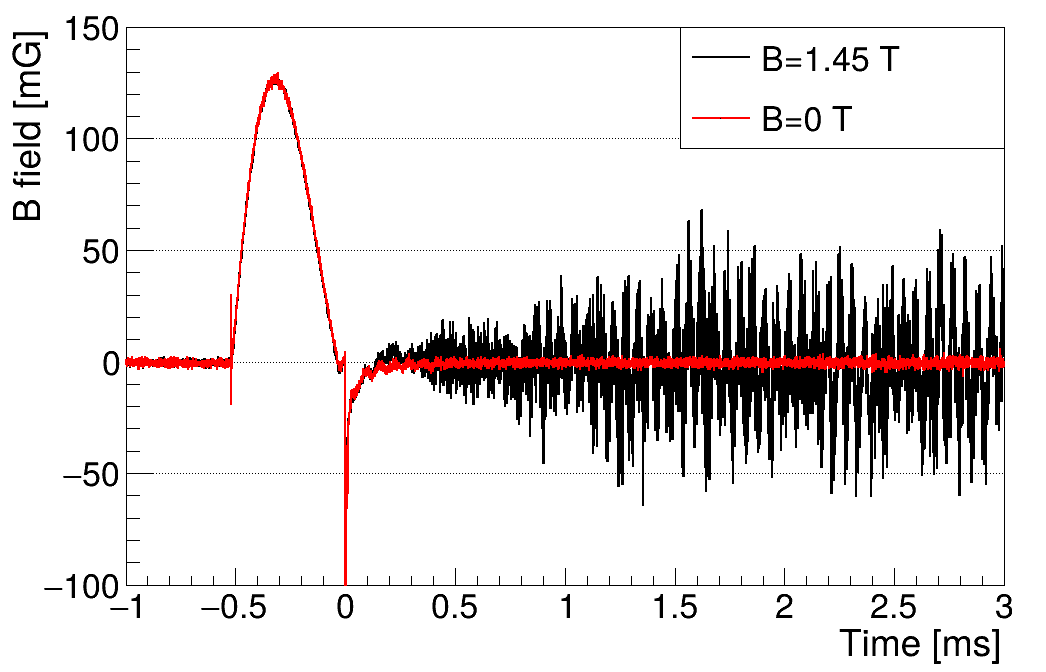}
        \caption{}
    \end{subfigure}\hfill
    \begin{subfigure}[b]{0.40\textwidth}
        \centering
        \includegraphics[width=\textwidth]{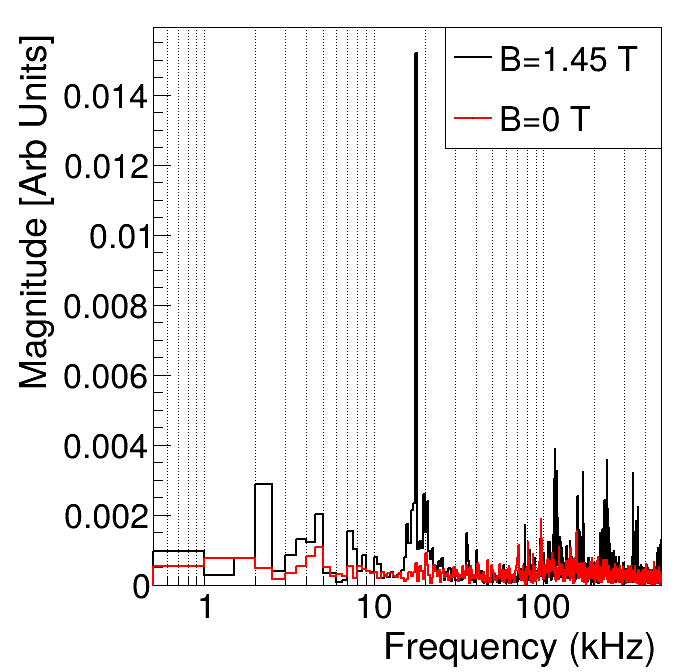}
        \caption{}
        \label{fig:transient_BonBoff_FFT}
    \end{subfigure}
    \caption{(a) Kicker transient measured with magnet on (black) and off (red). (b) FFT of the two transients, computed in the [1,3]~ms region. Data are treated without applying the smoothing procedure of Section~\ref{sec:smoothing}. Notice the different time window of panel (a) with respect to the same panel of Fig.~\ref{fig:smoothing}.}
    \label{fig:transient_BonBoff}
\end{figure}

The measured waveforms show oscillations at several frequencies lasting for milliseconds after a kick. The oscillations increase in number and amplitude when the magnet is turned on, at the nominal running conditions, as shown in Figure \ref{fig:transient_BonBoff}.
To study this effect, two techniques have been developed.

\begin{figure}[!ht]
    \centering
    \includegraphics[width=0.85\linewidth]{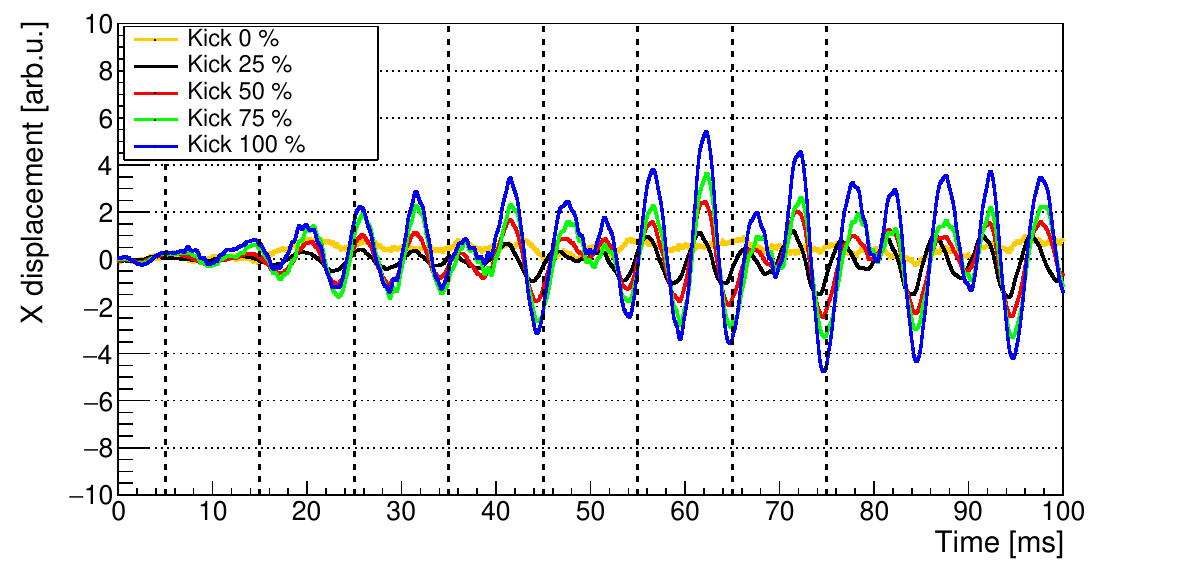}
    \caption{Laser horizontal spatial displacement measured with the quadrant photodiode at five different kicker set-points. Vertical dashed lines represent the temporal position of the 8 kicks.}
    \label{fig:quadrant_scan}
\end{figure}

\paragraph{Quadrant photodiode} A Thorlabs PDQ80A quadrant photodiode has been installed to detect mechanical vibrations by measuring movements of the laser beam after returning from the periscope. Figure \ref{fig:quadrant_scan} shows that the laser beam starts to vibrate when a train of 8 kicks is produced by the kickers, and that the vibration amplitude scales with the kicker strength. The quadrant photodiode is limited in bandwidth to 150 kHz and is not sensitive to the faster oscillations observed in the transient. However, the observation indicates that either the breadboard or the periscope do vibrate in sync with the kick pulses.

\paragraph{Quarter-wave plate}\label{sec:qwp}

The oscillations observed in the quadrant photodiode signals have been studied and compared with those observed in the polarimeter signals with the aid of a quarter-wave plate (QWP), described in Section~\ref{sec:Breadboard}. Placed right after HWPin, it can tune the ellipticity of the laser polarization going toward the TGG crystal. When rotated such that its fast axis is \SI{45}{\degree} away from the incoming linear light polarization, the outgoing polarization will be perfectly circular. A circularly polarized laser should not undergo any Faraday rotation when passing through a dielectric medium, making the magnetometer insensitive to magnetic transients.

\begin{figure}[!ht]
    \centering
    \begin{subfigure}{0.5\linewidth}
        \centering
        \includegraphics[width=\textwidth]{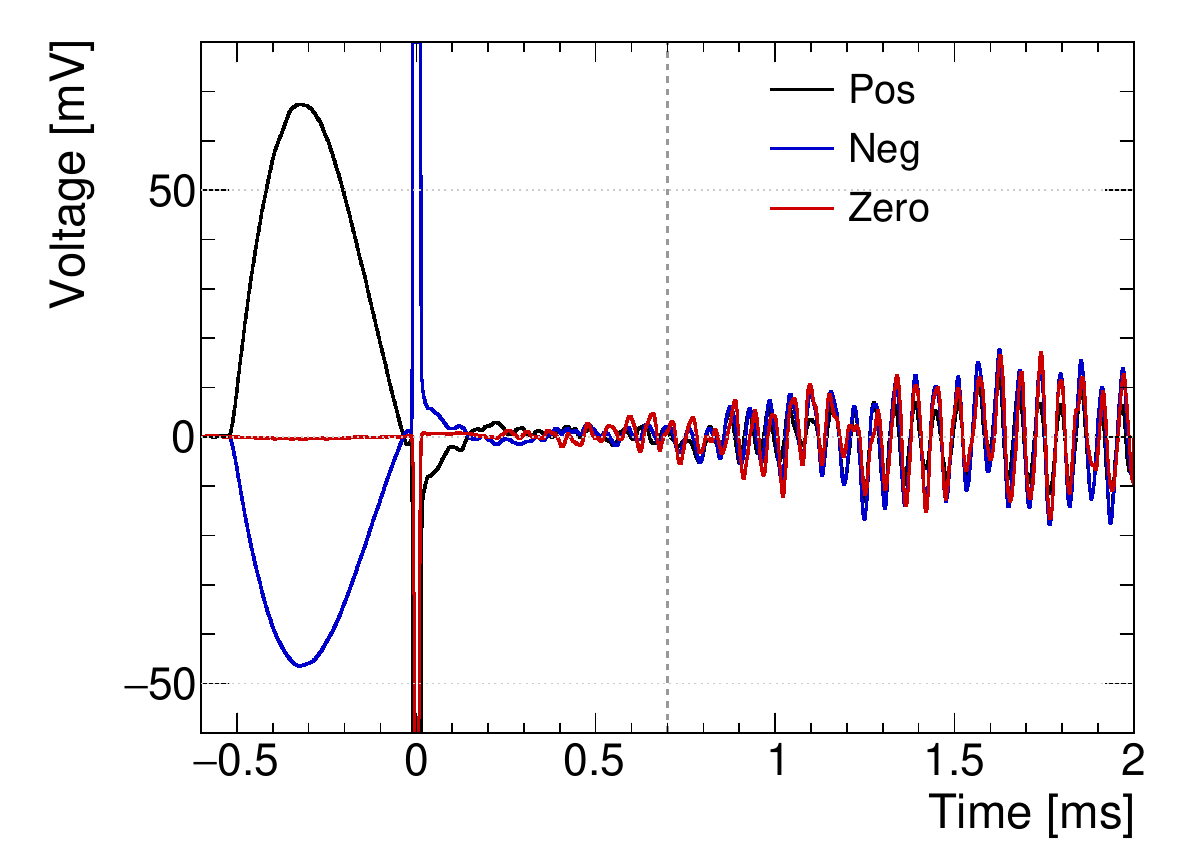}
        \caption{}
    \end{subfigure}\hfill
    \begin{subfigure}{0.5\linewidth}
        \centering
        \includegraphics[width=\textwidth]{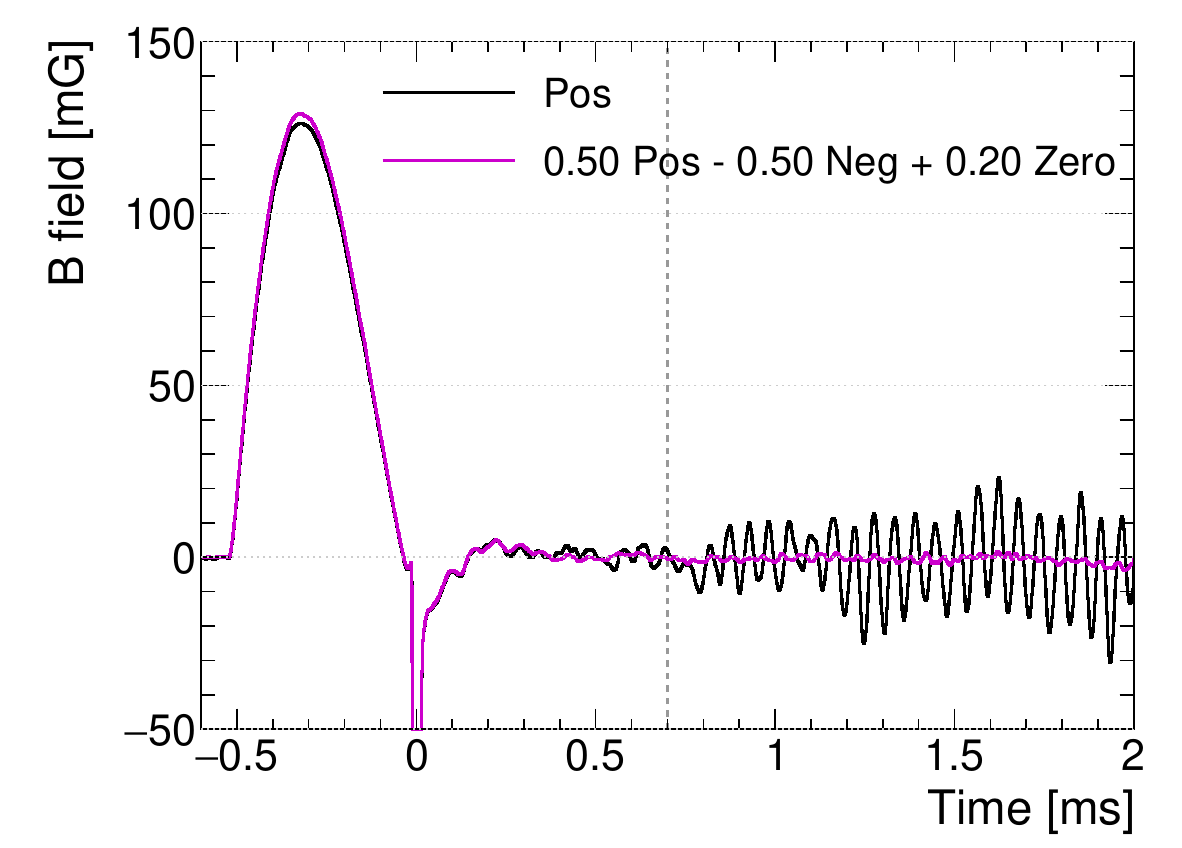}
        \caption{}
    \end{subfigure}
    \caption{(a) Kicker transient measured for three different QWP setpoints. The vertical dotted line marks the end of the $\omega_a$ measurement window. The data is not calibrated before linear combination and thus the vertical scale is in mV. (b) Calibrated waveform for positive QWP setpoint
    (black) compared to the optimal combination that minimizes the oscillations (purple).}
    \label{fig:QWP_minimization}
\end{figure}

A full scan of the QWP angle was carried out
and, taking the height of the Blumlein peak as reference value, an approximate oscillatory behaviour  was indeed observed with a periodicity of 180 degrees, as expected.
In particular, two angular positions with a maximum negative and a maximum positive signal were found, corresponding to the two perpendicular linear polarizations, and two positions with zero signal, corresponding to  two opposite circular polarizations. Figure~\ref{fig:QWP_minimization} shows the kicker transients measured at three QWP setpoints, i.e the two positive and negative maxima, and one of the zeros. The observed difference from a perfect sinusoidal behaviour and the positive maximum being slightly larger than the negative one are most probably related to the additional ellipticity introduced in the beam by  the mirrors present in the remaining optical path to the Verdet crystal.
However, while the three setpoints have completely different sensitivities to the kicker transient, in particular the zero point is almost insensitive, all exhibit similar oscillation amplitudes and phases from 1~ms onward.
This finding strongly suggests that the oscillations are not part of the magnetic transient, but are rather generated from vibrational effects. One hypothesis that could explain this observation is a rotation of the TGG crystal in the vertical plane that would change the effective length of the laser path inside the crystal. A rotation of 1~mrad, or 30~$\mu$m at the crystal edges, is sufficient to generate an effect of compatible magnitude. This hypothesis could not be tested.

The three waveforms were linearly combined to minimize the observed oscillations. The combination that minimizes the waveform RMS measured in the $[2,6]$ ms time window has been searched empirically with a fine coefficient scan and is found to be:
\begin{equation}\label{eq:vibration_cancelling}
    B(t) = 0.5\cdot \text{Pos}(t) - 0.5\cdot \text{Neg}(t) + 0.2\cdot \text{Zero}(t)\,,
\end{equation}
where \textit{Pos}, \textit{Neg}, and \textit{Zero} are the waveforms for the QWP set at the values corresponding to maximum positive, maximum negative and zero signals.
The resulting waveform is subsequently calibrated according to a magnet rampdown conducted at the end of the study. with QWP set to the zero-signal position.
Eq. \ref{eq:vibration_cancelling} has been used to treat the data used in the analysis of all transient magnetic fields.

%% file: sections/5.2.OperatingFiber.tex
\subsection{Operating the fiber magnetometer}
\label{sec:OperatingFiber}

\subsubsection{Fiber magnetometer installation}
The fiber magnetometer was installed primarily in the first kicker sector K1 (see section \ref{sec:kicker}), with one special data set in K3 for a direct comparison to the free-space laser magnetometer.

 The data-acquisition laptop was secured to a table on the false floor so that it could be easily accessed even during magnet-on conditions. Laser alignment was performed for the optical elements inside the laser enclosure in advance prior to magnetometer installation. The laser enclosure was installed just inside the 5~G line but outside of the projectile zone, near the electronics and within arms' reach of the $<5$~G region. The magnetometer itself, the necessary signal cables and fiber optics, the PicoScope, and the photodiode module and its batteries were installed within the projectile zone ($B>30$~G), secured to sturdy structures, and were not moved during magnet-on conditions.

The magnetometer was installed from the upstream end of the kicker cage and placed about 70~cm downstream between the kicker plates, not centered longitudinally but far enough from both ends of the plates to avoid end effects. Installation required opening two of the storage ring vacuum chamber CF ports, one at the upstream end of the kicker plates through which the magnetometer was installed and one slightly downstream of the magnetometer's final location. The latter port allowed for installation of the PEEK bridge and for position checks and adjustments. Much of the installation procedure was performed blind, requiring reaching around the tight corners into the vacuum chamber and feeling for features to place the hardware. Various devices including a webcam mounted to a thin board, a cell phone camera held at arms' length into the chamber, and a borescope were used during different installation periods to assess the magnetometer and fiber optic positioning from the open ports.

After opening both necessary blank CF flanges, the first items to be installed each time were the bridge at the downstream end of the assembly and a diving-board-shaped support at the upstream end directly in front of the open upstream flange. The bridge rested on sorbothane pads which have both the effect of damping vibrations and of providing a sticky surface to anchor the bridge in place, while the diving board was taped down with vacuum-compatible polyimide tape. A lower G-10 garolite guidance sheet was then loosely rolled to fit into the CF port and then unrolled inside the vacuum chamber and placed with one end on the bridge and one end on the diving board. The upstream end of the lower G-10 sheet was taped down to secure it in place, the downstream end was loosely captured laterally by the slot on the bridge and stopped fully against the end of the slot longitudinally. The upper G-10 sheet with fiber support bands was inserted the same way and placed with its downstream end on the diving board, in an initial position to accept the magnetometer. The magnetometer itself was placed into the vacuum chamber and onto the upper G-10 sheet, requiring  caution due to the fragile attached optical fibers and pre-aligned optics, with one person holding and guiding the $\sim$\SI{1}{m} long fibers while another handled the magnetometer itself.

Once the magnetometer was in place on the upper G-10 sheet, upstream of the kicker plates, the sheet was pushed downstream with guidance provided by the lower sheet. After the upper sheet and magnetometer reached their final location, coming into contact with the stop at the end, the upper sheet was taped down to secure its positioning. The fibers were loosely wound inside a short pipe section of the upstream CF port, isolating the fibers from the vacuum chamber with sorbothane pads cushioning points of contact.

\begin{figure}
    \centering
    \includegraphics[trim={0mm 280mm 0mm 530mm},clip,width=\textwidth]{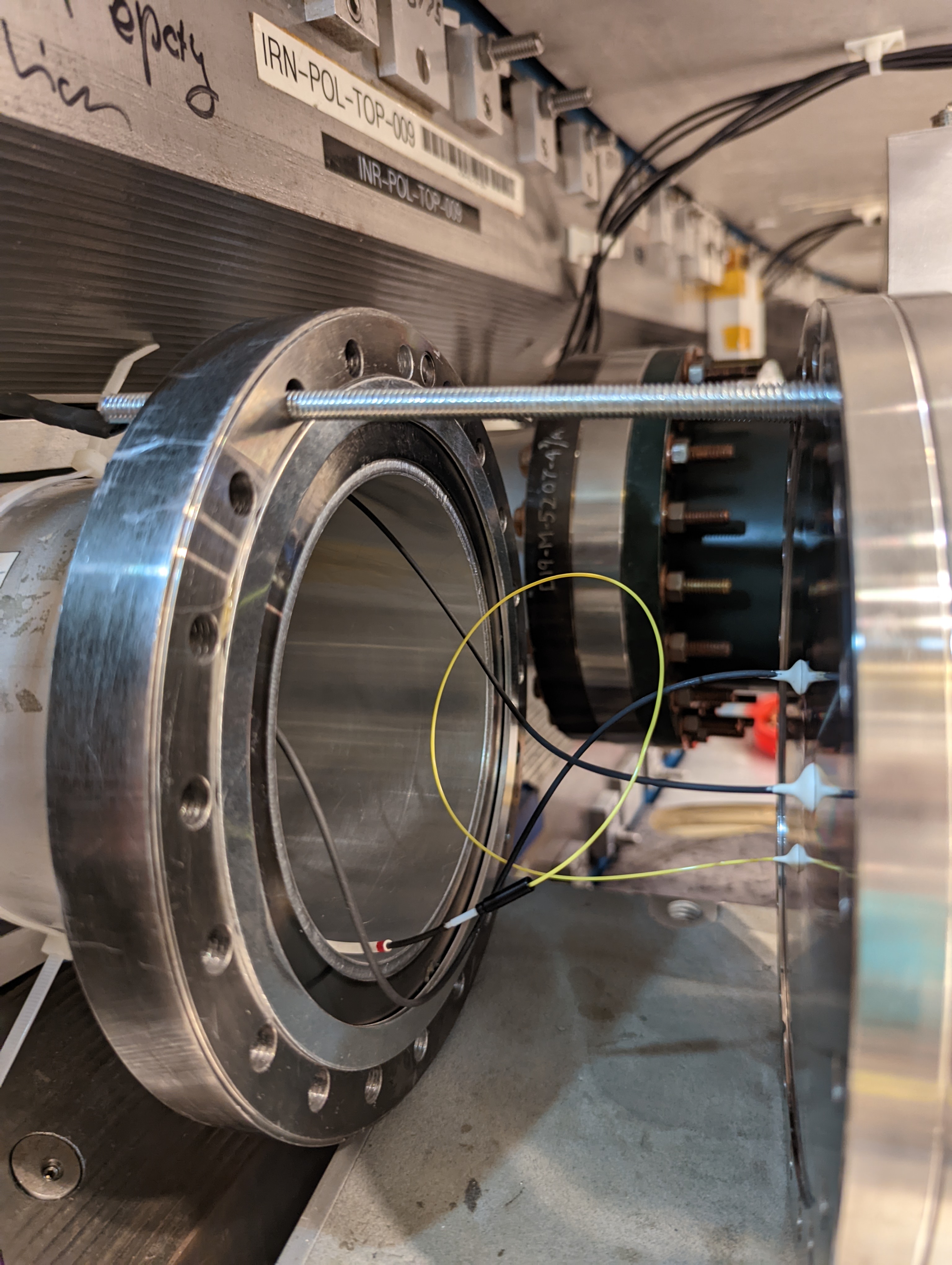}
    \caption{Installation of the fiber feedthrough flange, a critical step and component for the fiber magnetometer. Note the yellow (incident light) fiber from the feedthrough flange connected ferrule-to-ferrule to the incident light fiber of the magnetomter.}
    \label{fig:fiberflange}
\end{figure}

After confirming that the internal components ended up in the correct locations, the downstream port was closed up with its blank flange and the fiber feedthrough flange was brought up to the upstream port. To safely install the fragile feedthrough flange and make the internal fiber-to-fiber connections, the flange was secured on threaded rods, with a $\sim$\SI{6}{inch} gap to get hands between the flanges to connect the fibers. This stage of the procedure is illustrated in Figure~\ref{fig:fiberflange}. Once a fresh aluminum CF gasket was in place and the fibers were connected, the feedthrough flange was pushed up to the vacuum chamber flange while avoiding pinching the fibers. External to the vacuum chamber, the optical fibers of the feedthrough flange were connected to the photodiode module (for light leaving the magnetometer) and to the fiber from the laser (for light coming to the magnetometer). The photodiode module was mounted on a structure nearby the storage ring to keep the fiber optic run as short as possible.

\begin{figure}
    \centering
    \includegraphics[trim={28mm 10mm 8mm 0mm},clip,width=\textwidth]{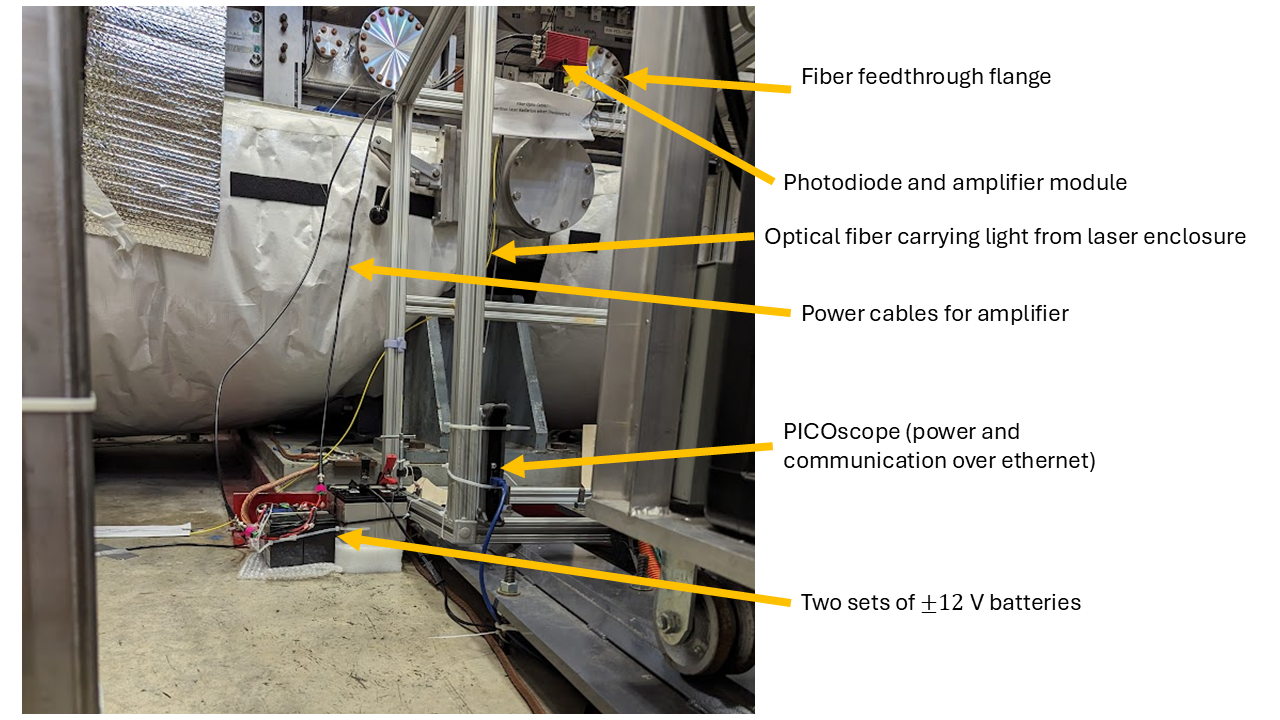}
    \caption{The part of the fiber magnetometer installation close to the ring, in the concrete floor region. These items were secured firmly before powering the magnet and not moved during magnet-on operations.}
    \label{fig:fibernearringinstallation}
\end{figure}

Coaxial cables with BNC connectors were run from the batteries up to the photodiode module for power and signal. The PicoScope and batteries were firmly secured to structures in the $>5$~G region so that they could be as close as possible to the magnetometer. Figure~\ref{fig:fibernearringinstallation} shows this part of the setup.

\subsubsection{Fiber magnetometer operation}
When it was time for data collection, the laser could be turned on with a key switch on its enclosure. The laser controller included a potentiometer controlling the laser's output power, which we ramped down to zero each time we turned off the laser, and ramped back up to the nominal intensity when we turned it on, using multimeter on the laser module's readback circuit to set the nominal power, and using a ceramic screwdriver when the magnet was powered since the enclosure was just beyond the 5~G line.

During the fast field transient measurements, triggering of the PicoScope digitizer was accomplished by feeding the kicker pulse train trigger through a delay generator and then an opto-isolator before the digitizer. Since all components other than the delay generator were powered by standalone batteries, this battery powered opto-isolator served to fully electrically isolate the entire fiber magnetometer system from all other electronics in the experiment and from building power.

A data collection script running on a laptop communicated with the PicoScope to collect data over 18 trains of 8 pulses and save the averaged trace as a binary file. No graphical user interface was developed for operation of the magnetometer, but a plotting script allowed us to check recently saved files to verify data quality. Furthermore, to save on power consumption from the deep cycle battery powering the system, the laptop was not connected to the internet, so the system was run mostly unattended with sporadic checks during data collections. Occasional faster-than-anticipated battery drains were the main source of data collection inefficiency given the lack of remote monitoring. Between data sets data was manually transferred over USB to a portable solid state drive to make the data available to analyzers.

For the final round of measurements in late 2023, we purchased a second set of batteries to reduce dead time associated with battery charging periods, but found that the extra batteries could not simply be recharged adjacently to the in-use batteries due to the chargers producing electromagnetic interference. After remedying this issue by relocating the charger to a distant area, having two sets allowed us to take longer continuous data sets before needing to charge. An external laser power monitor photodiode, continously recorded during data sets with a separate battery powered data logger, was also added for the 2023 installations.

\subsubsection{Fiber data calibration}\label{sec:umasscalibration}
Magnet ramps before and after data collection were recorded by the fiber magnetometer using the PicoLog program provided by PicoTech for the digitizer, which logged the input voltage from the transimpedance amplifier once per second over each $\sim1.5$~hour magnet ramp between 0 and 1.45~T. During each magnet ramp with the fiber magnetometer, the incident light's polarization vector rotates through more than 3 full turns. Data from each ramp provides a set of parameters for calculating a calibration factor in mG/mV, which is applied to kicker transient measurements to convert voltage readings into magnetic field readings.

\begin{figure}
\centering
\includegraphics[width=\textwidth]{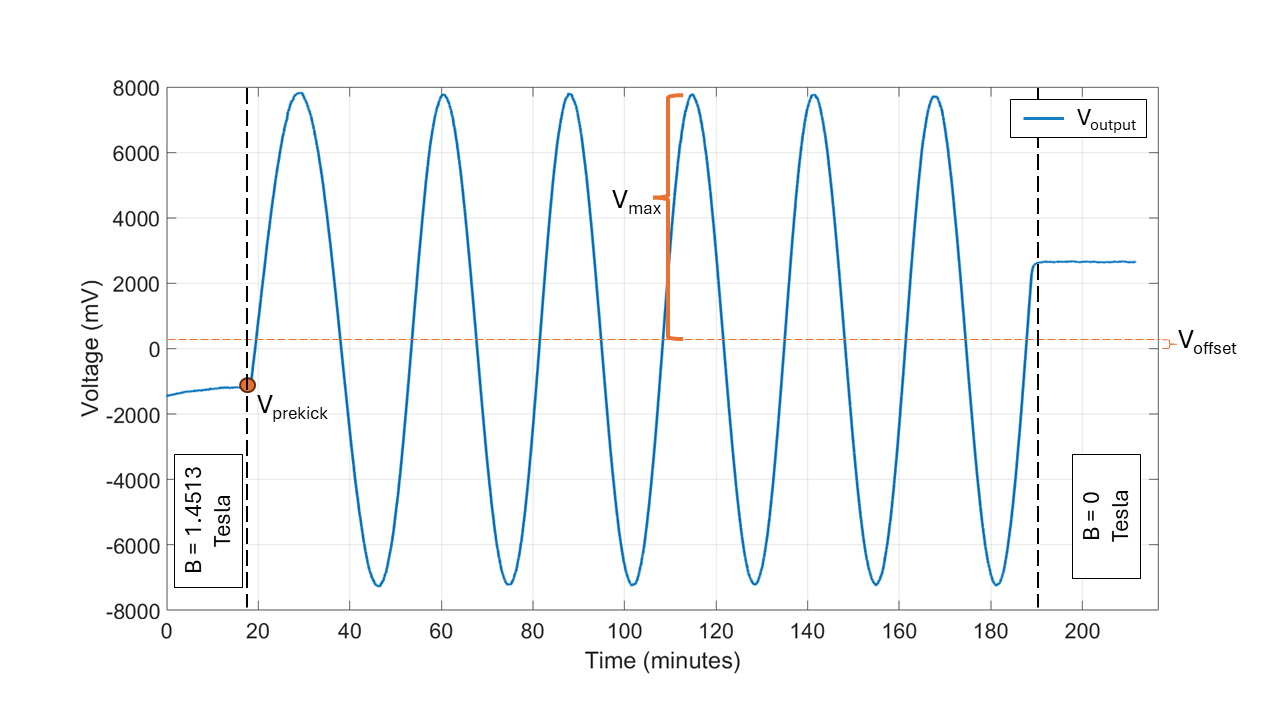}
\caption[Magnet Rampdown Plot]{Fiber magnetometer output during a magnet rampdown (1.4513 to 0 Tesla), showing parameters for fiber magnetometer calibration.}
\label{fig:FiberMagnetRampLabeled}
\end{figure}

The calibration procedure developed for the fiber magnetometer uses parameters gathered from ramp data to evaluate the derivative of $B$ with respect to $V_\text{output}$ as described in Section \ref{sec:measurement_principle}, at the $V_\text{output}$ level present prior to each kick. The calibration equation is derived in Equations~\ref{eqn:CaliDerivation1} - ~\ref{eqn:CaliDerivation3}, with parameters from the ramp illustrated in Figure~\ref{fig:FiberMagnetRampLabeled}.

\begin{equation} \label{eqn:CaliDerivation1}
V_\text{output} = V_\text{offset} + V_\text{max}\sin(2(\phi_0 + vBL))
\end{equation}
\begin{equation} \label{eqn:CaliDerivation2}
B = \frac{1}{2vL}(\sin^{-1}\Big(\frac{V_\text{output} - V_\text{offset}}{V_\text{max}}\Big) - 2\phi_0)
\end{equation}
\begin{equation} \label{eqn:CaliDerivation3}
\frac{dB}{dV_\text{output}}\Bigg|_{V_\text{prekick}} = \frac{\pm 1}{2vL} (V_\text{max}^2 - (V_\text{prekick} - V_\text{offset})^2)^{-1/2}
\end{equation}

In Eq.~\ref{eqn:CaliDerivation3}, the $\pm$ sign is included to indicate that the sign of $dB/dV_\text{output}$ depends on where $V_\text{prekick}$ falls in the cycling of the sine in Eq.~\ref{eqn:CaliDerivation1}, as the $\sin^{-1}$ in Eq.~\ref{eqn:CaliDerivation2} is a local-branch inverse. This derivative serves as a first-order calibration factor, as first order was sufficient for calibrating the small voltage signals during the kicker transient field. In addition to the illustrated parameters $V_\text{max}$, $V_\text{offset}$, and $V_\text{prekick}$, the effective Verdet constant $v$ for the TGG crystals was also calculated from each ramp, by evaluating the total polarization angle rotation $\Phi$ across the ramp's magnetic field change using $v = (\Phi_\text{fullField} - \Phi_\text{noField})/(1.4513 \text{ Tesla * } 0.029 \text{ meters})$. The effective Verdet constant for the fiber magnetometer's TGG crystals for 405-nm light was found to be $456\pm1$~rad/Tm. Uncertainties in each calibration factor are assigned based on error propagation of uncertainties in the parameters from each ramp. These uncertainties are typically dominated by contributions of 0.5\% - 1\% from the $V_\text{max}$ and $V_\text{prekick} - V_\text{offset}$ parameters, while contributions from Verdet constant and crystal length are negligible at less than 0.2\%.

The sensitivity of the fiber magnetometer decayed over time, due to long-term changes in laser output and transmission efficiency through the incident fibers. As such, each magnet ramp provided a calibration factor corresponding to the fiber magnetometer's sensitivity during the time of the ramp. We interpolated the sensitivity evolution between ramps, during periods of kicker transient measurements, by tracking the voltage-signal size of the consistent field feature from the Blumlein charging pulses, which were present immediately prior to each kicker pulse. Visible in Figure~\ref{fig:FigKick1Shape}b, the Blumlein charging pulses served as a standard for tracking sensitivity evolution across kicker transient datasets collected at different times but the same installation location. Blumlein charging pulse amplitudes were measured to be sufficiently consistent for this purpose, varying at only the few percent level when comparing their amplitudes in datasets collected immediately after the magnetometer had been calibrated by a magnet ramp.

\subsubsection{Fiber data processing}
\begin{figure}
    \centering
    \includegraphics[width=0.7\textwidth]{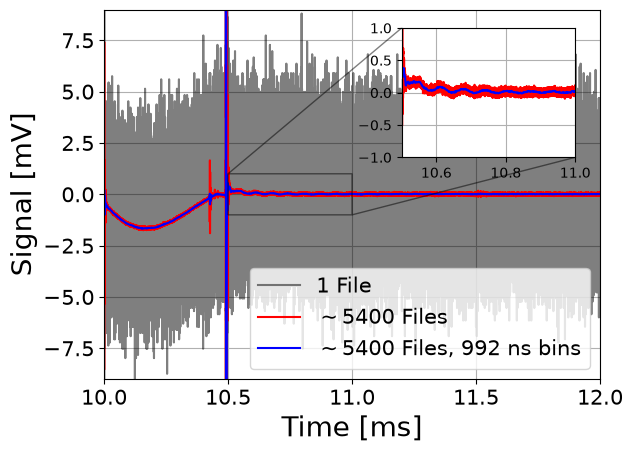}
    \caption{Demonstration of the averaging and smoothing required to measure a clean signal with the fiber magnetometer, showing only the first kick in the train of 8 recorded in each file measured only with one file (18 measurements) and all 5400 files of this data set ($\sim10^5$ measurements) with and without the $\mu$s-scale binning. Note that in this figure the calibration has not been applied to scale the recorded voltage to a magnetic field perturbation; the calibration constant is negative so this plot is flipped relative to Figure~\ref{fig:transient_shape}, and this data is not aligned to set the kick to $t=0$ but is rather in the time units of the recorded data where the first kick is at about 10.5~ms.}
    \label{fig:averaging}
\end{figure}

Datasets were processed according to the following procedure: First, basic data quality cuts were made to remove files saved near the time of a kicker spark or during other periods during which the kicker magnets were not operating properly. Next, a point-by-point average was taken over all files in each dataset. In the average, the 62.5~MS/s (16~ns intervals) data were binned down to 992~ns windows (62 of the original time series samples) to filter out high frequency noise. Lastly, the transient data from each of the 8 kicks were aligned to a common start time and averaged together (after determining that the transient behavior was the same within uncertainties for each of the 8 kicks). It is worth emphasizing how much data was required to achieve the smooth traces used in the analysis: any single measurement from this device contains a significant amount of noise, but the repeatable nature of the measurement and statistical nature of the noise allows hundreds of thousands of measurements to be averaged to reveal a smooth, reproducible signal. This is demonstrated in Figure~\ref{fig:averaging}. Traces from the fiber magnetometer shown in Figure~\ref{fig:transient_shape} each contain $8000\sim16000$ data files, comprising $\mathcal{O}(10^6)$ kicker transient signals.

%% file: sections/6.Systematics.tex
\section{Systematic uncertainties of the two magnetometers}
\label{sec:Systematics}

This section summarizes and quantifies the sources of systematic uncertainty that have been identified.
It presents the final assessment of the systematic uncertainties, updating the results previously reported in
\cite{schreckenberger_fast_2021} and in \cite{PhysRevA.103.042208}.

\subsection{Calibration uncertainty}\label{sec:unc_calibration}

\begin{figure}[!ht]
    \centering
        \includegraphics[width=0.65\linewidth]{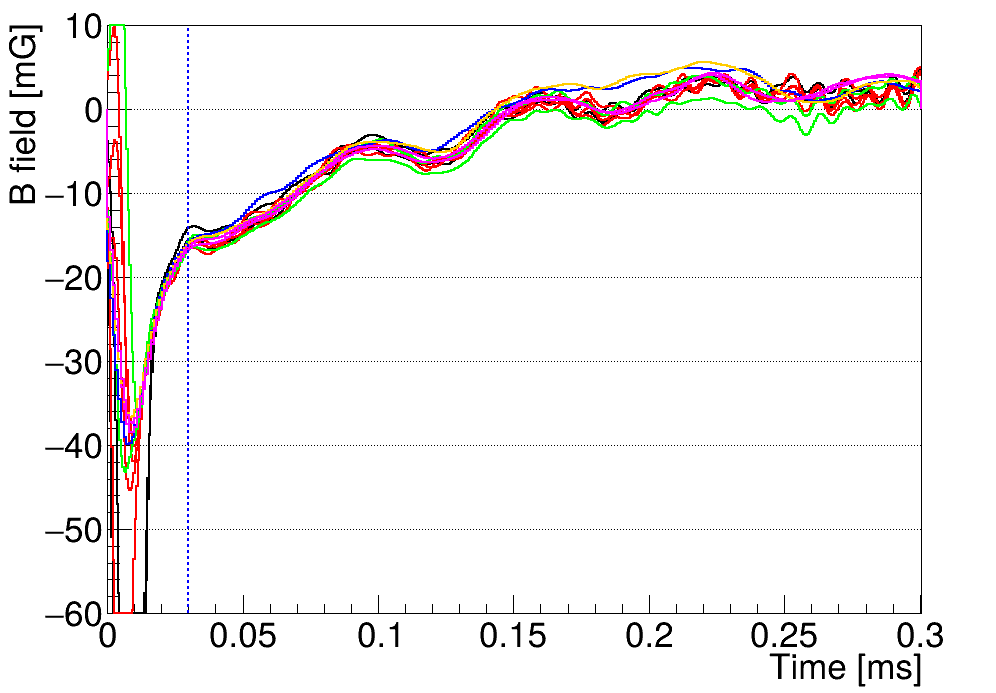}
        \caption{Magnetic transient measured with the free-space magnetometer across several campaigns. The blue dashed vertical line indicates the start of the $\omega_a$ measurement window.}
        \label{fig:R0R1_all_traces}
\end{figure}

The uncertainties relative to data calibration are dominated by the magnet ramp measurements conducted to determine the magnetometer sensitivities. These measurements are typically performed at the beginning or end of a transient measurement campaign. To account for changes in sensitivity during a measurement period due to effects such as waveplate adjustments and optical alignment shifts, the sensitivity is tracked by means of the amplitude of the Blumlein peak field present during each transient measurement. For the free-space magnetometer, the calibration systematic uncertainty is estimated from the variance of the calibrated transient at \SI{30}{\us} measured across several campaigns conducted in 2023 and 2024, displayed in Figure~\ref{fig:R0R1_all_traces}. This corresponds to a relative uncertainty of 3\%. For the fiber magnetometer, the calibration uncertainty for each installation period is quantified using error propagation on the parameters from the magnet ramp measurements as described in Section~\ref{sec:umasscalibration}, resulting in an uncertainty of approximately 1\%.

\subsection{Smoothing uncertainty}

As described in Section~\ref{sec:acquisition}, a smoothing algorithm is applied to transient measurement data from the free-space magnetometer to suppress high-frequency oscillations above 50 kHz. These oscillations are faster than the \wa period and therefore do not contribute significantly to the $B_k$ correction. While the original and smoothed waveforms differ by \SI{1.3}{mG} at 30~$\mu$s and as much as \SI{20}{mG} in the [0.03,0.7] ms region, the integral of the difference over the same interval is only 0.01 mG$\cdot$ms. These differences are included as systematic uncertainties in the free-space magnetometer results. No smoothing algorithm was applied to data from the fiber magnetometer.

\subsection{Vibration uncertainty}

For the free-space magnetometer, supplementary transient measurements at the center radial position were performed with several  polarization settings, as described in Section~\ref{sec:qwp}. A linear combination of these measurements, Eq.~\ref{eq:vibration_cancelling}, is used to cancel mechanical vibrations. However, without a complete understanding of the source of these vibrations, this procedure could either subtract genuine magnetic transients or fail to fully correct for other vibration-induced signals. To assess the impact of this ambiguity, the computation of $B_k$ was performed both using the transient without vibration cancellation and using the vibration-cancelling combination determined in Section~\ref{sec:qwp} (Figure~\ref{fig:QWP_minimization}). The difference between the two results is taken as a conservative estimate of the systematic uncertainty associated with mechanical vibrations for the free-space magnetometer.

For the fiber magnetometer, the circular polarization approach was not possible for construction reasons. Nevertheless, the utilization of fiber-optics and mechanical vibration suppression systems greatly reduced the amplitude of vibration noise. Additionally, supplementary measurements performed with inverted magnetic-field sensitivity helped to distinguish between signals from the transient field and noise from fiber vibrations. The vibration uncertainties for the fiber magnetometer transient results were estimated to be 0.7 mG from the standard deviation of the trace after completion of the transient signal, in the time window 0.7 to 9.5 ms after kick.

\subsection{Position uncertainty}
\label{sec:unc_position}

The TGG crystals have a finite length, and the magnetometers measure the average magnetic field along the path of the laser light through the crystals. If the transient field is not spatially uniform, the measured average depends on the exact position of the crystals. The transient field was found to vary spatially in both amplitude and shape, in the radial and vertical directions, across the muon storage region. This spatial dependence was modeled both with the magnetometer \textit{in-situ} and through dedicated measurements using a kicker replica in a controlled laboratory environment. Details on the spatial models are discussed in \cite{PRD456}.
For both magnetometers, the positioning of the periscope holders is performed manually in the confined space of the storage region under restricted viewing conditions. Uncertainties in the crystal position therefore propagate into uncertainties in the measured transient. During installation of the bridge structures for both magnetometers, cameras are used to assist with positioning and to confirm, to the extent possible, that the crystals are centered and that the bridges do not contact the bottom of the kicker cage.

\begin{figure}[!ht]
    \centering
    \includegraphics[width=0.6\linewidth]{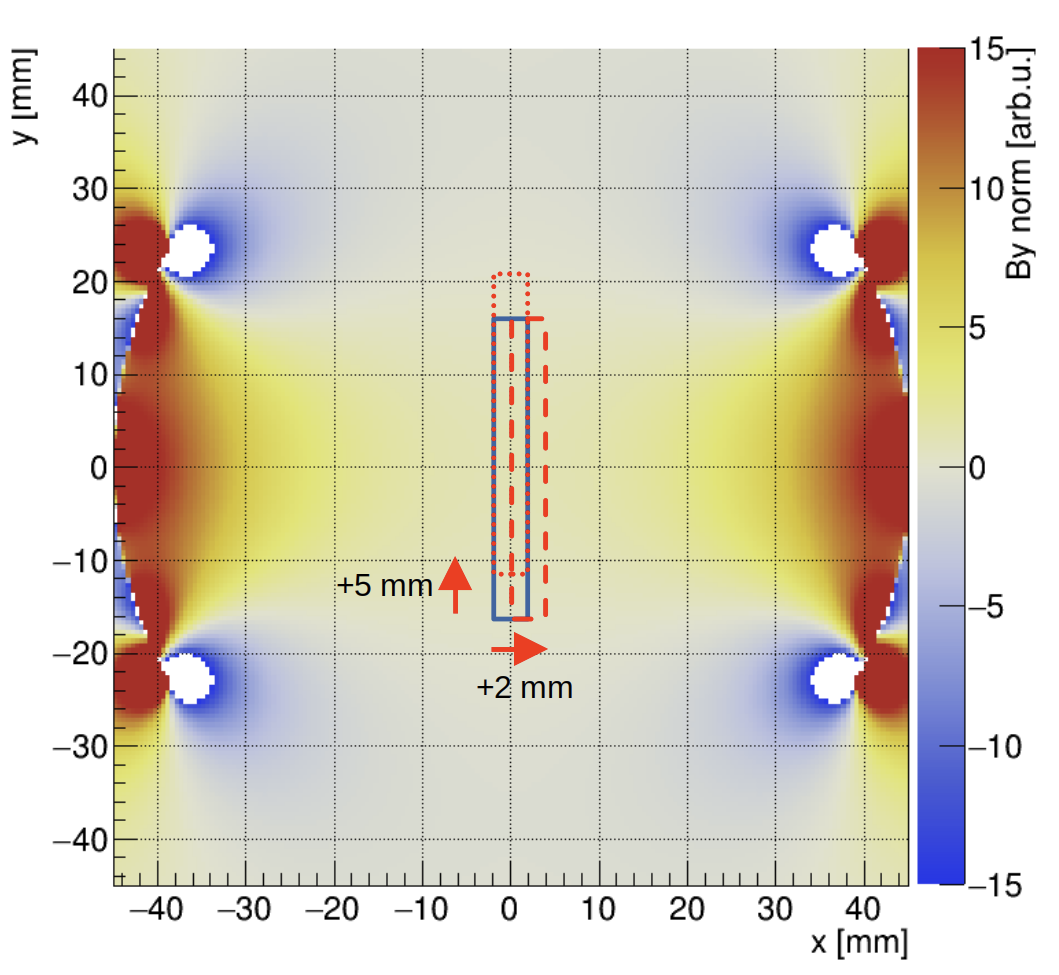}
    \caption{Illustration of the nominal free-space laser TGG crystal position (blue, solid line) and the shifted positions used to estimate the relative systematic uncertainty (red dashed lines). The color map indicates the relative magnetic transient strength with respect to the central point (0,0) mm according to the laboratory-derived spatial model.}
    \label{fig:position_uncertainty}
\end{figure}

For the free-space magnetometer, the position uncertainty is conservatively estimated to be 2~mm in the radial direction and 5~mm in the vertical direction. Figure~\ref{fig:position_uncertainty} shows the nominal and shifted (x+2 mm, y+5 mm) crystal positions in the storage region, atop the spatial dependence model used in the analysis. The two contributions are summed in quadrature, resulting in an overall systematic uncertainty of 1.3~mG at t=30~$\mu$s and 0.03~mG$\cdot$ms when integrated over the [0.03,0.7] ms window.

For the fiber magnetometer, the position uncertainty is estimated to be 3~mm in the radial direction and 1~mm in the vertical direction. Using the spatial dependence model, this results in a relative systematic uncertainty of 2.6\%, corresponding to 0.4~mG at t=30~$\mu$s.

\subsection{Trace shape uncertainty}
\label{sec:unc_shape}

\begin{figure}[!ht]
    \centering
    \includegraphics[width=0.7\linewidth]{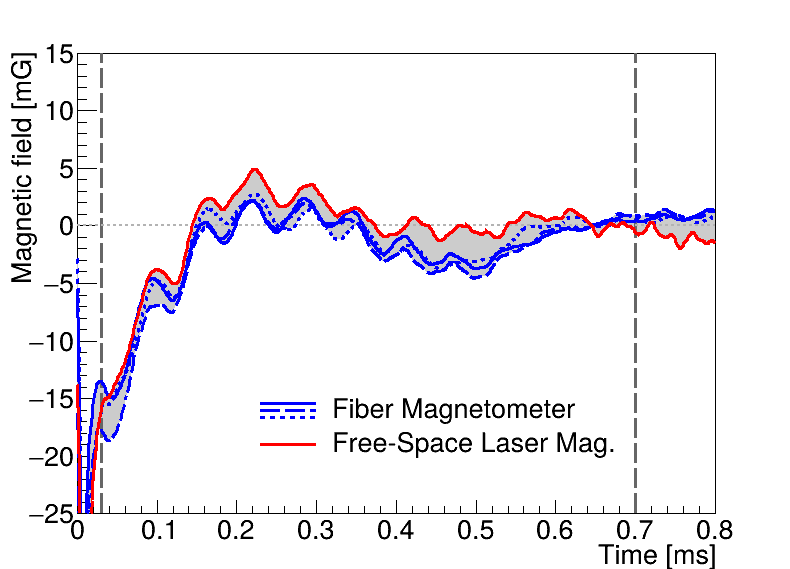}
    \caption{Comparison of the kicker transients measured by the two magnetometer systems.}
    \label{fig:transient_shape}
\end{figure}

The installed positions for the two magnetometer systems differed in their relative azimuthal coordinates within the K1 and K3 measurement regions. Figure~\ref{fig:transient_shape} compares the transient shapes measured by the two systems at these locations, showing final results from three azimuthal locations with the fiber magnetometer and one azimuthal location with the free-space magnetometer. No strong azimuthal dependence in the transient field is expected; however, small construction differences among the kicker plates can introduce measureable variations as a function of azimuthal position. The differences observed in Figure~\ref{fig:transient_shape} between measurements performed at the various azimuthal locations using the fiber magnetometer (blue lines) and the free-space magnetometer (red line) can therefore be attributed to an unknown combination of differences in the kicker regions, the azimuthal coordinates, or the performance of the two systems. The maximum observed deviation among all measurements within the [0.03,0.7] ms $\omega_a$ measurement window is 4 mG.

This effect is taken into account when combining the two measurements, as detailed in
\cite{PRD456},
and its contribution to the systematic uncertainty is shown in table \ref{tab:bk}.

\subsection{Spatial dependence and azimuthal coverage}
To determine of the contribution of the transient field to the systematic uncertainty on the determination of the total magnetic field that determines the muon anomalous precession,
two additional  effects have to be considered: the field spatial dependence  and the azimuthal coverage of the kicker plates.

\begin{figure}[!ht]
    \centering
    \includegraphics[width=0.6\linewidth]{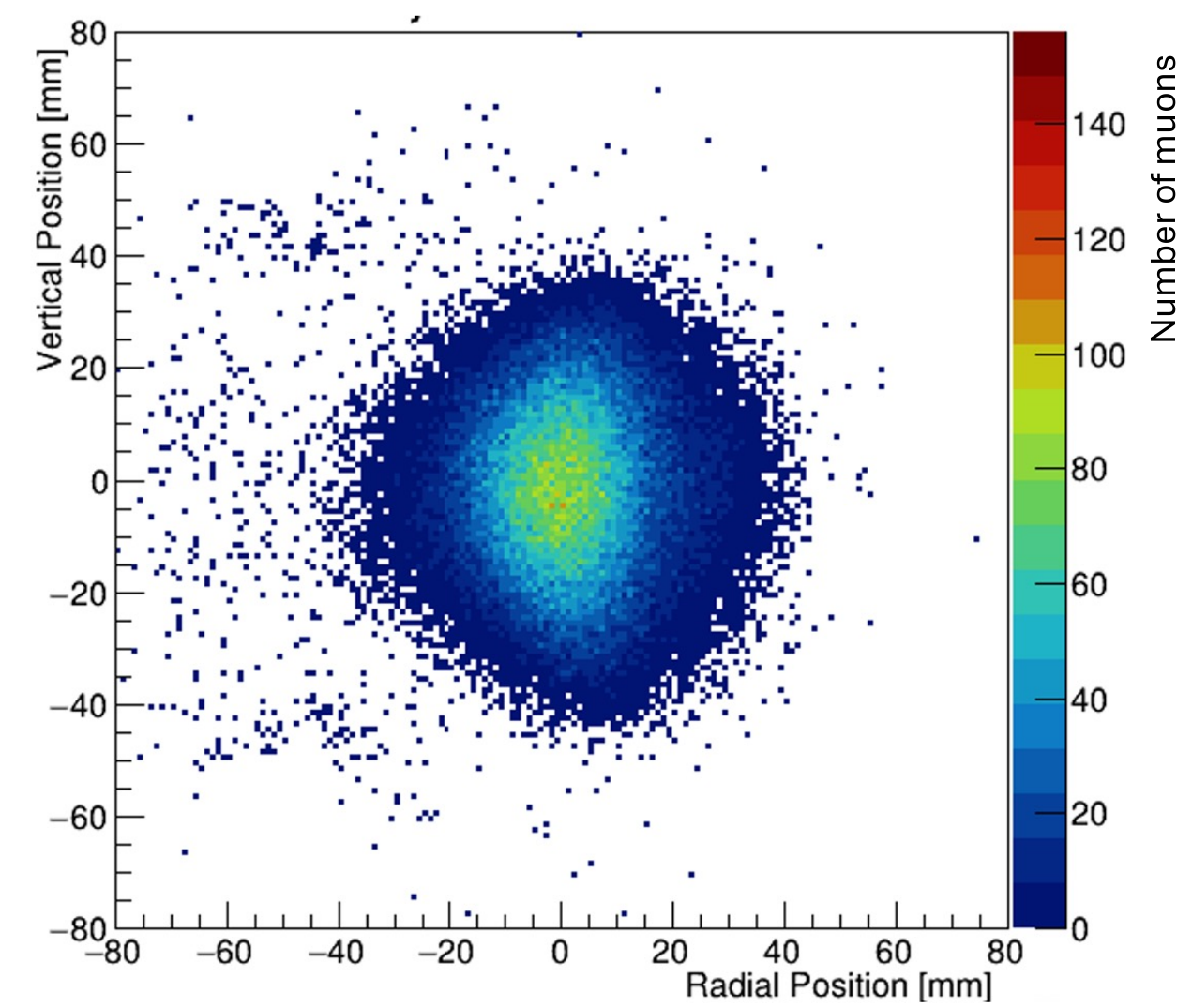}
    \caption{Muon beam transverse shape.}
    \label{fig:MuonBeamTransverseShape}
\end{figure}

The muon beam transverse shape has a width of $\simeq$\SI{2}{cm}, with tails up to \SI{40}{mm} (see fig.\ref{fig:MuonBeamTransverseShape}), thus it is important to know the value of the transient field in the whole storage region
and not just at its center.
To do this,
measurements using a mock-up of the kicker plates
and vacuum chamber were made to develop a model of
the transverse spatial dependence of the kicker transient
field. The mock-up used the same materials and relative dimensions as the real kicker, though smaller by a
factor of 1.21.
Magnetic fields in the mock-up were created by
running
AC currents in the 2-5~MHz range and
the resulting magnetic fields were measured over a grid of points using pickup coils.
The contributions of eddy currents
induced in the plates were isolated from the primary driving current by comparing the measured field maps with
predictions from the Biot-Savart law for a uniformly distributed current through the kicker plates. The eddy
currents produce strong current peaks at the edges of the
kicker plates and lower currents in the midplane, resulting in significant changes in the field distribution relative
to the uniform-current Biot-Savart law prediction. These
eddy currents are expected to persist into the muon storage interval and decay over a time scale of \SI{50}{\micro\second}
 to \SI{100}{\micro\second}.

Using these measurements, two spatial models were developed: one based on eddy currents induced in the kicker
plates alone, and another for eddy currents induced in
both the kicker plates and the vacuum chamber.
The plates-only model agreed with
the radial-offset measurements in the experimental hall of the kicker
transient field, while the plates-and-chamber model disagreed (it predicted a stronger but flatter radial dependence). This was unexpected, as the real system is expected to have eddy currents in the plates and the chamber, and no explanation was found for why the chamber
eddy currents might not contribute significantly. Rather
than providing a definitive model of the spatial dependence, these results are used to set limits on the possible spatial dependence. The plates-only model, which is
consistent with the observations, is used to calculate the
central value of the correction, while the difference between the two models
is used as a spatial-modeling uncertainty, as reported in Table~\ref{tab:bk}.

\vspace{\baselineskip}
An additional effect that needs to be taken into account is related to the fact that the three kicker plates cover only $\simeq 8\%$ of the storage ring circumference, even if  transient fields may extend beyond the angular region spanned by the plates.

Due to the limited accessibility inside the storage ring, the field outside the kicker region could only be measured at a distance of \SI{11}{cm} upstream of the kicker. Consequently, a systematic uncertainty of $17\%$ was estimated and assigned to the integrated transient field and included in the evaluation of the total systematic uncertainty in Table~\ref{tab:bk}.

%% file: sections/7.Results.tex
\section{Results and discussion}
\label{sec:Results}

The two magnetometer systems described in this article have been used to measure, in a redundant and complementary manner, the transient magnetic fields induced by eddy currents generated by  kicker pulses in the Muon \gm Experiment at Fermilab. This transient field dies out exponentially in approximately 100 $\mu$s, although residual oscillations persist throughout the period over which the muon magnetic anomaly is measured, as illustrated in Figure~\ref{fig:transient_shape}.

Table~\ref{tab:final_results} compares the transient field amplitude  measured by the two magnetometers at the reference time of \SI{30}{\micro\second} after the kick, corresponding to the start time of the evaluation of the muon anomaly \amu.
The ''-'' sign in the table is related to the fact that
the kicker field is opposite to the main field in order to shift the muon trajectory into the center of the ring (see Fig.~\ref{fig:kick}).

\begin{table}[!ht]
    \centering
\begin{tabular}{lrr}
\toprule
    & Fiber & Free-space  \\
    & (mG) & (mG) \\
    \midrule
    {\bf Transient field amplitude} & {\bf -15.2} & {\bf -15.9}\\
    \midrule
    Uncertainties: & & \\
    \hspace{1cm}Position     & 0.4 & 1.3  \\
    \hspace{1cm}Calibration  & 0.2 & 0.5  \\
    \hspace{1cm}Vibration    & 0.7 & 0.04  \\
    \hspace{1cm}Smoothing    & - & 1.3  \\
    {\bf Total uncertainty} & {\bf 0.8} & {\bf 1.9} \\
    \bottomrule
    \end{tabular}
    \caption{Measured transient field and associated uncertainties in mG at the reference time t=30~$\mu$s after the kick pulse for the two magnetometers.}
    \label{tab:final_results}
\end{table}

The effect of the transient field on the measured muon anomaly $a_\mu$ is evaluated by averaging the fields measured by the two magnetometers and integrating over time according to Eq.~\ref{eq:IntegralCorrection}. The procedure is described in Section~VIII.A of Ref.~\cite{PRD456}.
The correction to the main field for the final year of data taking\footnote{The correction depends on the spatial distribution of the muons and may vary, at the ppb level, between different data-taking periods.} is $-37 \pm 22$~ppb, as shown in Table~\ref{tab:bk}.
Note that a negative correction to the field corresponds to a positive correction to $a_\mu$, since $B$ appears in the denominator of Eq.~\ref{eq:amu}.
The uncertainty associated with this correction is dominated primarily by the limited knowledge of the spatial distribution of the transient field within the storage ring and, secondarily, by the limited ability of both systems to get rid of the mechanical vibrations induced by the current kicks.\\

\begin{table}[htbp]
\centering
\begin{tabular}{lrrrrr}
\toprule
 & Contribution \\
 & to Muon \gm \\
 &(ppb) \\
\midrule
{\bf Transient field correction to $B$} & {\bf -36.7} \\
\midrule
Uncertainties: & \\
\hspace{1cm}Position & 1.9 \\
\hspace{1cm}Calibration & 0.4 \\
\hspace{1cm}Vibration &  10.7 \\
\hspace{1cm}Smoothing & 0.1 \\
\hspace{1cm}Spatial model & 15.5 \\
\hspace{1cm}Azimuthal factor &  6.4 \\
\hspace{1cm}Trace shape &  9.6 \\
{\bf Total uncertainty} &  {\bf 22.1} \\
\bottomrule
\end{tabular}
\caption{
Correction (in ppb) to be applied to the main $B$-field to account for the effect of the kicker transient field, combining measuremets of both magnetometers. This correction varied, at the ppb level, over the different data-taking years, depending on the transverse distribution of the muons delivered by the Fermilab accelerator complex.}
\label{tab:bk}
\end{table}

In conclusion, the two magnetometers described in this paper allowed to measure the  transient field induced by kicker eddy currents at the few mG level, with a temporal resolution of order \SI{1}{\micro\second} over the \SIrange{30}{700}{\micro\second} interval. Using an alternative faster photodiode, the systems were also able to measure the main kick  ($\sim$\SI{230}{G} amplitude and $\sim$\SI{120}{ns} duration) with a temporal resolution of a few ns.
The two magnetometers have demonstrated robust and reliable operation while achieving the required sensitivity and temporal resolution for the characterization of the kicker-induced transient field.

The free-space laser magnetometer allowed for a precise control of the incoming and outgoing polarizations through half-wave and quarter-wave plates mounted on a breadboard outside the vacuum chamber. However, the effect of mechanical vibrations caused by the kicker pulses, amplified by the propagation of the laser beam through air between the external breadboard and the crystal, resulted in large oscillations of the signal. They could only be partially removed via Eq.~\ref{eq:vibration_cancelling}, particularly for kicks beyond the first in each of 8-kick pulse sequence (see Fig.~\ref{fig:quadrant_scan}). As a consequence, vibration-related effects constitute one of the largest contributions to the final uncertainty of this transient-field measurement. A possible improvement for this system could be a better mechanical isolation of the periscope from vibrations of the vacuum chamber.

The fiber magnetometer, thanks to its fiber-optic cables greatly reducing the free-space laser propagation, is  more stable against fluctuations due to mechanical vibrations. With comparable vibration levels across all kicks in each 8-kick pulse sequence, averaging over all measured transient signals allowed for a better reductions of noise arising from mechanical effects. However, as the fiber magnetometer polarimeter could not be tuned after the installation, no adjustments to it was possible during operation. In particular, the difference signal could not completely be zeroed at the operating $B_0$\SI{1.45}{T} static magnetic field value. For the same reason, the fiber magnetometer could not perform the free-space magnetometer's vibration-cancelling procedure that could improve its performances even further.

The use of these two different and complementary approaches made the determination of the transient magnetic field and its associated uncertainty more robust against systematic effects.\\

%% file: sections/acknowledgments.tex
We thank the Fermilab management and staff for their strong support of this experiment. We thank the Muon \gmtwo\ Collaboration, as well as our university and national laboratory engineers, technicians, and workshops, for their tremendous support in contributing to the construction and implementation of the magnetometers. We thank the Kicker group for their contribution to setting up the system in a challenging environment.

The Muon \gmtwo\ Experiment was performed at the Fermi National Accelerator Laboratory, a U.S. Department of Energy, Office of Science, HEP User Facility. Fermilab is managed by Fermi Forward Discovery Group, LLC, acting under Contract No. 89243024CSC000002.
Additional support for the experiment was provided by the U.S. DOE Office of Science through the offices of HEP, NP, ASCR, by the U.S.-Japan Science and Technology Cooperation Program in HEP, by the National Science Foundation (USA), by the Istituto Nazionale di Fisica Nucleare (Italy), by the Science and Technology Facilities Council (UK) and the Royal Society (UK) under Grant No.~URF$\backslash$R1$\backslash$231503, by the National Natural Science Foundation of China (Grant No. 12475108, 12305217, 12075151), by the Ministry of Science, ICT and Future Planning (MSIP), the National Research Foundation of Korea (NRF), and the Institute for Basic Science under Project Code No.~IBS-R017-D1 (Republic of Korea), by the German Research Foundation (DFG) through the Cluster of Excellence PRISMA+ (EXC 2118/1, Project ID 39083149) and the Cluster of Excellence PRISMA++ (EXC 2118/2, Project ID 39083149), by the European Union Horizon 2020 research and innovation programme under the Marie Sk\l{}odowska-Curie Grant Agreements No. 101006726 and No. 734303, by the European Union STRONG 2020 project under Grant Agreement No. 824093, and by the Leverhulme Trust, LIP-2021-014.